\documentclass{ws-jai}
\usepackage[flushleft]{threeparttable}

\usepackage{amsmath,amsfonts,amssymb}
\usepackage{graphicx}
\usepackage[colorlinks=true, allcolors=blue]{hyperref}
\usepackage{siunitx}
\DeclareSIUnit\arcmin{arcmin}
\usepackage{subcaption}

\begin{document}

\catchline{}{}{}{}{} %

\markboth{J. Studer et al.}{Dish Metrology for the HIRAX Radio Interferometer}

\title{Dish Metrology for the HIRAX Radio Interferometer}

\author{Jennifer Studer$^{1}$, Devin Crichton$^{1}$, Alexandre Refregier$^{1}$, Julian Adamek$^{1}$, Keshav Bechoo$^{2,3}$, H. Cynthia Chiang$^{4,5}$, Chandrachud B. V. Dash$^{2,3}$, Dirk I. L. de Villiers$^{6}$, Aditya Krishna Karigiri Madhusudhan$^{4,5}$, Martin Kunz$^{7}$, Kavilan Moodley$^{2,3}$, Warren Naidoo$^{2,3}$, Tasmiya Papiah$^{2,3}$, Liantsoa F. Randrianjanahary$^{2,3}$, Edwin Retana-Montenegro$^{8}$, Ajith Sampath$^{7}$, Corrie P. Ungerer$^{2,3}$, Anthony Walters$^{2,3}$, and Amanda Weltman$^{9}$}

\address{
$^{1}$Institute for Particle Physics and Astrophysics, ETH Zurich, Zurich, Switzerland\\
$^{2}$Astrophysics Research Centre, University of KwaZulu-Natal, Westville Campus, Durban 4000, South Africa\\
$^{3}$School of Agriculture and Science, University of KwaZulu-Natal, Westville Campus, Durban 4000, South Africa\\
$^{4}$Department of Physics, McGill University, 3600 Rue University, Montreal, QC H3A 2T8,
Canada\\
$^{5}$Trottier Space Institute, McGill University, 3550 University Street, Montreal, QC H3A 2A7, Canada\\
$^{6}$Department of Electrical and Electronic Engineering, Stellenbosch University, Stellenbosch, South Africa\\
$^{7}$Department of Theoretical Physics, University of Geneva, 24 quai Ernest-Ansermet, CH1211 Genève 4, Switzerland\\
$^{8}$UNISA Centre for Astrophysics and Space Sciences, College of Science, Engineering and Technology, University of South Africa, Cnr Christian de Wet Rd and Pioneer Avenue, Florida Park, 1709 Roodepoort, South Africa\\
$^{9}$High Energy Physics, Cosmology and Astrophysics Theory Group, Department of Mathematics and Applied Mathematics, University of Cape Town, Cape Town 7700, South Africa
}

\maketitle

\corres{$^{1}$Further author information: (Send correspondence to J. Studer: E-mail: studerje@ethz.ch)\\}

{\renewcommand{\thefootnote}{}%
\footnotetext{Preprint of an article submitted for consideration in Journal of Astronomical Instrumentation \textcopyright\ 2026 copyright World Scientific Publishing Company, \url{https://www.worldscientific.com/worldscinet/jai}}}

\begin{abstract}
The Hydrogen Intensity and Real-time Analysis eXperiment (HIRAX) is a radio interferometer being built in South Africa that will perform \qty{21}{\centi\meter} intensity mapping. The large-scale structure of the Universe is traced by neutral hydrogen, and its redshifted \qty{21}{\centi\meter} emission is the cosmological signal HIRAX aims to observe. Due to the presence of foregrounds that are several orders of magnitude brighter than this signal, it is crucial to know the primary beams, and hence the dish surfaces, with high precision. We present the metrology procedure performed on the HIRAX dishes and the molds used to construct them. To measure the surfaces, a laser tracker and a photogrammetry system are used, complemented by a radio reflectometer to measure the depth of the embedded aluminum mesh. We find that the surfaces of all three surveyed molds have a polar root-mean-square (pRMS) error below \qty{0.6}{\milli\meter}. Reflectometer measurements show that the mesh is embedded at a uniform depth in the dish, confirming that measuring the fiberglass surface is a valid approximation of the reflective surface. We validate the dish surface accuracies and find that all dishes measured in the factory fulfill the requirement of a pRMS below \qty{1.0}{\milli\meter}. However, 17 of the first 37 dishes installed on site developed mount-induced quadrupole distortions. We present two mitigation methods and a procedure to reduce or remove these distortions in existing dishes. This procedure reduced the average pRMS of the affected dishes from \qty{1.7}{\milli\meter} to \qty{0.9}{\milli\meter}, and a follow-up measurement of one dish after about five months indicates that the surface continues to relax toward its factory shape. We then demonstrate how the measured surface deviations can be propagated into primary beams and visibilities and compare them with a fiducial dish--feed model. Our procedure allows us to identify and correct issues early in the dish production process and validate them directly on site. Performing metrology is essential to understand and control systematics for cosmological intensity mapping with HIRAX and similar experiments.
\end{abstract}


\section{Introduction}\label{sec:introduction}
Understanding dark energy remains one of the central open questions in cosmology. A powerful probe of the cosmic expansion history is the Baryon Acoustic Oscillation (BAO) scale, which serves as a standard ruler in the large-scale structure of the Universe. Measuring the BAO scale over a range of redshifts allows us to constrain cosmological parameters such as those related to the dark energy equation of state. This requires surveys of very large cosmic volumes. The \qty{21}{\centi\meter} line is a forbidden hyperfine transition of atomic hydrogen (HI) that is detectable due to the large quantities of HI present in our Universe \cite{Liu_2020}. The observed frequency of the \qty{21}{\centi\meter} line provides a precise redshift, and hence the line-of-sight distance, of the emitting HI. Combined with the angular position on the sky, this distance information enables three-dimensional mapping of the HI distribution over large cosmic volumes. In HI intensity mapping (IM), we do not resolve individual sources, but rather observe the integrated \qty{21}{\centi\meter} emission of many unresolved sources \cite{meerklasscollaboration2026hiintensitymappingmeerkat, CHIME2023}. Consequently, we can map the large-scale structure of the Universe efficiently using HI as a tracer of the underlying matter field.

The Hydrogen Intensity and Real-time Analysis eXperiment (HIRAX) is a radio interferometer array currently under construction in South Africa \cite{Crichton_2022}. HIRAX will initially consist of 128 dishes, each with a diameter of \qty{6}{\meter} and a focal length of \qty{1.26}{\meter}. HIRAX is designed to perform an HI IM survey of \qty{15000}{deg^2} of the southern sky spanning a frequency range of \qtyrange{400}{800}{\mega\hertz}, which corresponds to a redshift range of 0.775--2.55. To reach high sensitivity to the angular scales probed, the HIRAX dishes will be placed in a redundant array layout, producing many nominally identical baselines. Precise telescope calibration and a thorough understanding of systematic errors are paramount, as the brightness temperature of the foreground emission exceeds that of the target \qty{21}{\centi\meter} signal by roughly five orders of magnitude \cite{Liu_2020}, risking contamination if not properly modeled. The primary foreground sources are Galactic and extragalactic point sources and diffuse synchrotron emission from the Milky Way.

The primary beam describes the direction-dependent sensitivity of each individual dish. To effectively subtract foregrounds and detect the \qty{21}{\centi\meter} signal, the primary beam uncertainty \cite{Shaw2014} must be well-controlled. Unmodeled perturbations of the primary beam cause foreground emission to leak into the cosmological observation window. If these perturbations are too large, systematic uncertainties overwhelm the cosmological signal, making it impossible to reliably recover the HI power spectrum.

Such beam perturbations arise from mechanical deviations of the telescope from its design. In simulations for HERA \cite{DeBoer_2017}---a radio interferometer of similar design to HIRAX---feed displacement was shown to cause such leakage \cite{Kim_2022}. Beam perturbations also arise from dish surface deviations relative to an ideal paraboloid of revolution. The first way to mitigate this is to keep such perturbations small through tight mechanical requirements, for example on the feed position and the dish surface accuracy. For the dish surface, the HIRAX Telescope Mechanical Assembly (TMA) requirements specify a root-mean-square (RMS) surface error below \qty{1}{\milli\meter} \cite{Crichton_2022}. Remaining deviations must be characterized and included in the beam model. Metrology serves both purposes: it verifies that the requirements are met and provides the measured geometry as input for beam simulations. Other complementary methods for characterizing the primary beam include holography \cite{Berger:2016ejd}, solar transits \cite{CHIME:2022lkg}, drone-based measurements \cite{Chang:2015zka, Tyndall2024}, and beam reconstruction from satellite passes \cite{Neben:2016edi, Berger_2026}.

To meet the dish requirements, the molds made for the dish production and the assembly jigs must meet even stricter tolerances, necessitating precise surveying of all components. For the Deep Dish Development Array \qty{6}{\meter} (D3A6), which served as a test-bed for technologies used by HIRAX and CHORD \cite{CHORD}---an experiment similar to HIRAX, but observing the northern sky---the surface RMS error increased by approximately \qty{40}{\percent} from the mold to the final dish \cite{Mohammad2022}. Assuming similar behavior for HIRAX, the mold surface errors must be kept below \qty{0.7}{\milli\meter} RMS. It is crucial to find out whether the same error propagation holds for HIRAX and to make sure that only dishes that meet the required target accuracy and precision are used. For this purpose, a metrology procedure has been established, covering the plug (a master pattern with the same shape as the reflector surface), the molds, and the dishes. It uses a laser tracker, a photogrammetry system, and a reflectometer. The same equipment is also used to verify the placement of the feed relative to the dish; these results, together with the achieved dish precision, are presented by \citet{Studer2026}. Here, we focus on the metrology methodology for the dish surface.

In Section~\ref{Dishes}, we describe the TMA and dish production process. Section~\ref{sec:equipment} presents the three measurement devices used for metrology, along with the calibration and data analysis routines. The results of the plug, mold, and dish measurements are presented in Sections~\ref{plug},~\ref{molds}, and~\ref{dishes}, respectively. Finally, Section~\ref{forwarding} provides an outlook on propagating the dish metrology results into beam models and simulating their impact on the cosmological observations.

\section{HIRAX Dish Production}\label{Dishes}
The HIRAX dishes are prime-focus reflector antennas with a diameter of \qty{6}{\meter}. Their focal ratio (f/D) is 0.21 \cite{Sampath_2026}, which places the focal point inside the dish. This deep-dish geometry reduces ground spillover and cross-coupling between adjacent dishes, at the expense of an under-illuminated reflector and hence a lower aperture efficiency. The four fiberglass molds are made from one plug. The plug was 3D-cut in two pieces in Cape Town, whereas the molds and dishes are produced locally by Advanced Fibreform\footnote{\url{https://carbon-fibre.co.za/}} in Carnarvon, South Africa, near the array site, which is at Swartfontein. Each mold is laminated onto the plug and then removed (``pulled''), yielding a negative copy of the plug surface, on which the dishes are subsequently produced. Each dish therefore reproduces the shape of the plug. The dishes are fabricated by vacuum infusion \cite{vacuuminfusion}. After a release agent is applied to the mold, a \qty{0.2}{\milli\meter} thick layer of dry glass-fiber fabric, called the ``tissue'', is laid up on the mold surface. It is directly followed by a layer of aluminum mesh with diamond-shaped openings of \qtyproduct{1.6 x 3.2}{\milli\meter}. Further layers of glass-fiber fabric then cover the mesh and add stability and thickness to the dish. The layup is sealed under a vacuum bag, and resin is drawn into the evacuated stack. The final dish is approximately \qty{2}{\milli\meter} thick, increasing to up to \qty{5}{\milli\meter} at the edge. After curing, a square fiberglass backing ring is bonded to the rear surface, the dish is pulled from the mold, and its front surface is painted. 

\begin{figure}[h]
    \centering
    \begin{subfigure}[b]{0.48\textwidth}
        \centering
        \includegraphics[width=\linewidth]{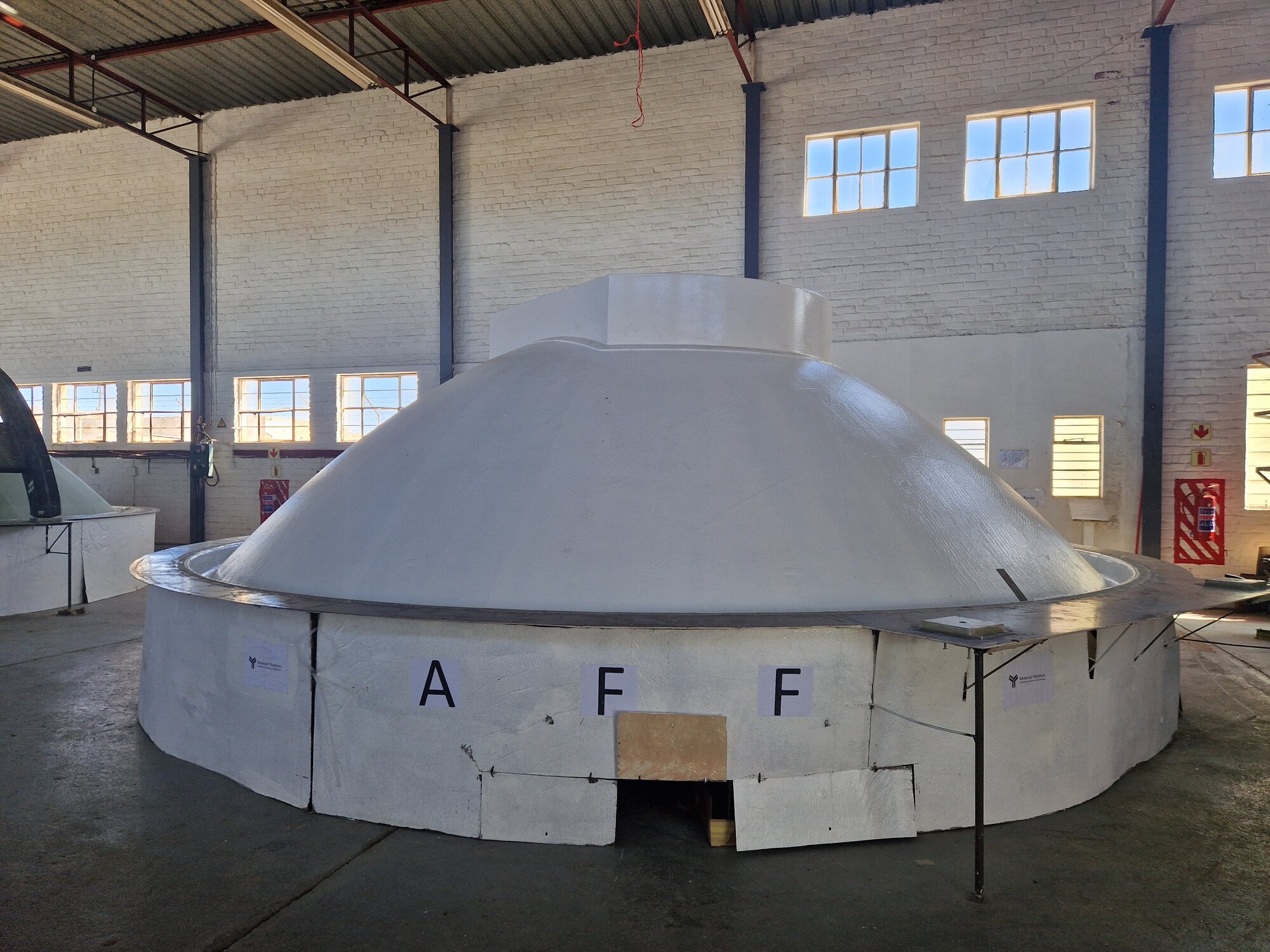}
        \caption{}
        \label{fig:dish_on_mold}
    \end{subfigure}
    \hfill
    \begin{subfigure}[b]{0.48\textwidth}
        \centering
        \includegraphics[width=\linewidth]{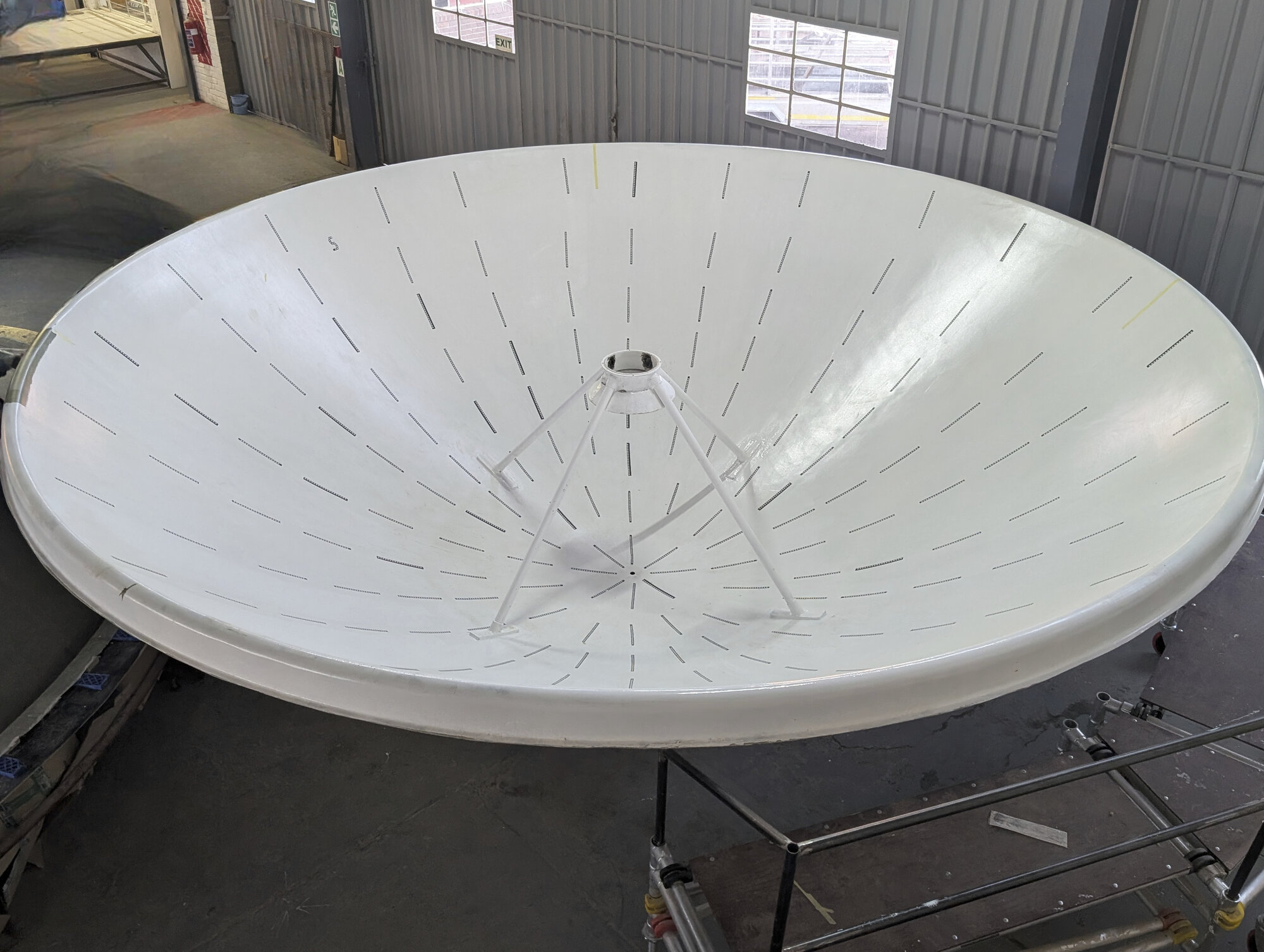}
        \caption{}
        \label{fig:dish_with_feed}
    \end{subfigure}
    \caption{Key steps in dish production: (a) a reflector sitting on a mold with the backing ring attached, and (b) a dish with assembled feed legs.}
    \label{fig:dishproduction}
\end{figure}

Figure~\ref{fig:dishproduction} illustrates a dish fabricated on its mold and one assembled with the feed legs. The backing ring, which supports the dish, is made using a dedicated mold (Figure~\ref{fig:dish_on_mold}). The feed is attached to a central hub supported by four fiberglass legs, which are bonded to the reflector using four feet positioned over locator features on the dish surface (Figure~\ref{fig:dish_with_feed}). Each dish is mounted on a steel mount that can survey a wide sky area by rotating $\pm\ang{30}$ from zenith in elevation via a portable gear and is attached directly to the foundation.

\section{Metrology Equipment}\label{sec:equipment}
To assess the accuracy and precision of the dishes, we use three different metrology devices: a photogrammetry system, a laser tracker, and a reflectometer. These devices are also used for the verification and construction of the jigs and setups involved in the dish production.

The three metrology methods have different strengths and trade-offs, making them suitable for different applications. Photogrammetry requires targets in the form of stickers to be placed on the surface. The point cloud density therefore depends on the number of targets, which in our case is about \num{3000} points per dish. Features smaller than the target spacing are not resolved. However, once the targets are placed, the measurement can be performed quickly (approximately \qty{15}{\minute} per dish) and repeated on exactly the same points. The measurement is contact-free, and since all targets are measured relative to each other, it is insensitive to movements of the dish as a whole. It can therefore also be performed outdoors on site, with the dish on its mount. 

The laser tracker, in contrast, measures the position of a retro-reflector that is moved across the surface and creates a 3D point cloud from these positions. The point density is limited only by how densely the operator covers the surface; in our case, this yields a dense point cloud of several \num{e4} points per dish. The coordinate points are available in real time, which allows for direct feedback during rework or leveling. However, a measurement takes approximately \qty{40}{\minute} per dish and requires a controlled environment and a stable platform, since the object must not move relative to the tracker during the measurement. Additionally, the laser tracker has to be placed high enough and inclined so that it has a line of sight to the entire inner surface of the dish. We therefore use the laser tracker mostly for the plug and the molds, and photogrammetry for the dishes in the factory and on site (Section~\ref{sec:dishsurface}). 

Both optical methods measure the outer fiberglass surface, whereas the radio waves are reflected by the embedded aluminum mesh. The reflectometer is the only method that probes the mesh directly, but it is only suited for spot checks of the mesh depth relative to the surface rather than for full-surface measurements.

\subsection{Photogrammetry}\label{sec:photogrammetry}
\begin{figure}[t]
    \centering
    \begin{subfigure}[b]{0.48\textwidth}
        \centering
        \includegraphics[width=\linewidth]{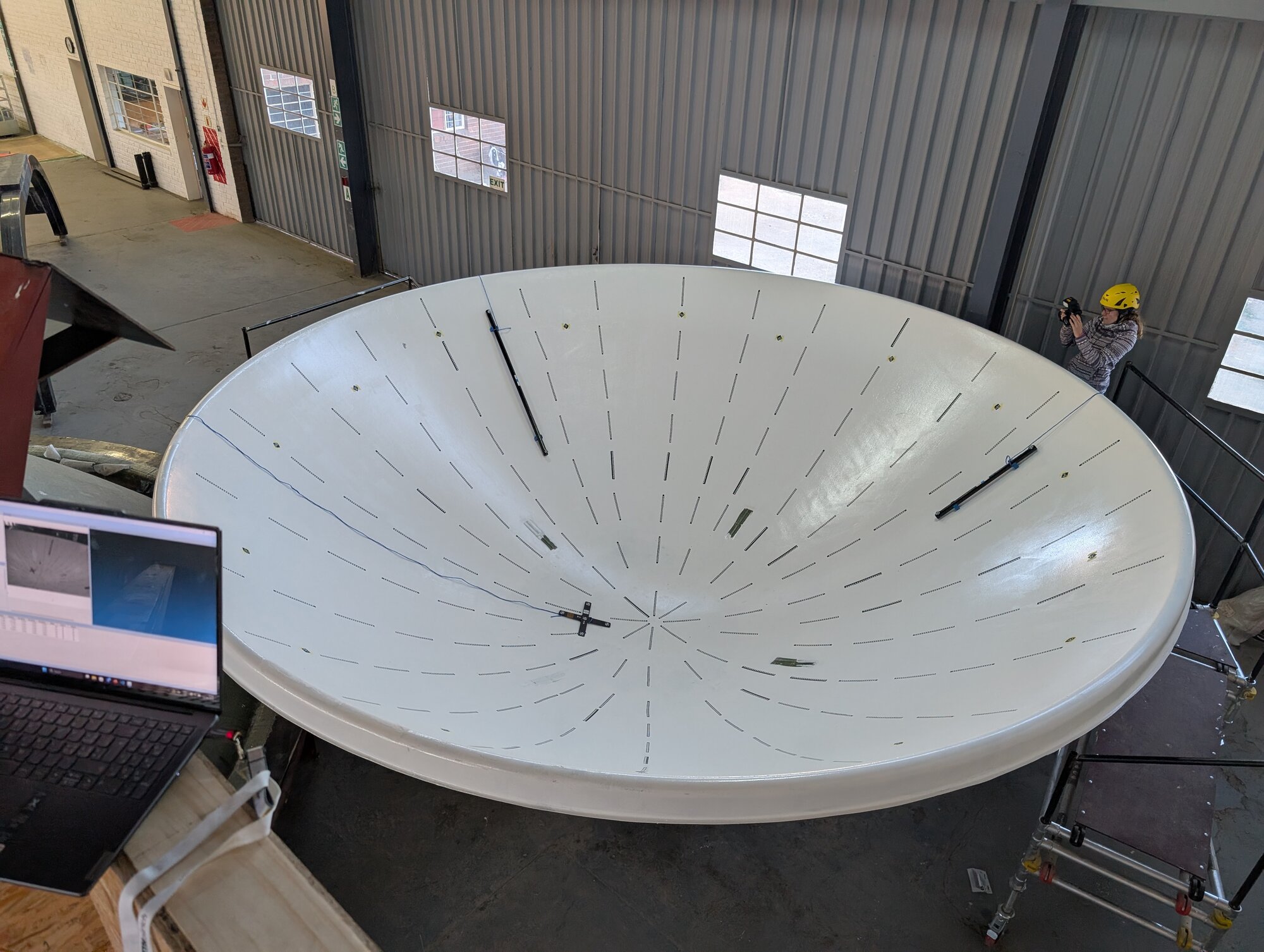}
        \caption{}
        \label{fig:dpa_img}
    \end{subfigure}
    \hfill
        \begin{subfigure}[b]{0.48\textwidth}
        \centering
        \includegraphics[width=\linewidth]{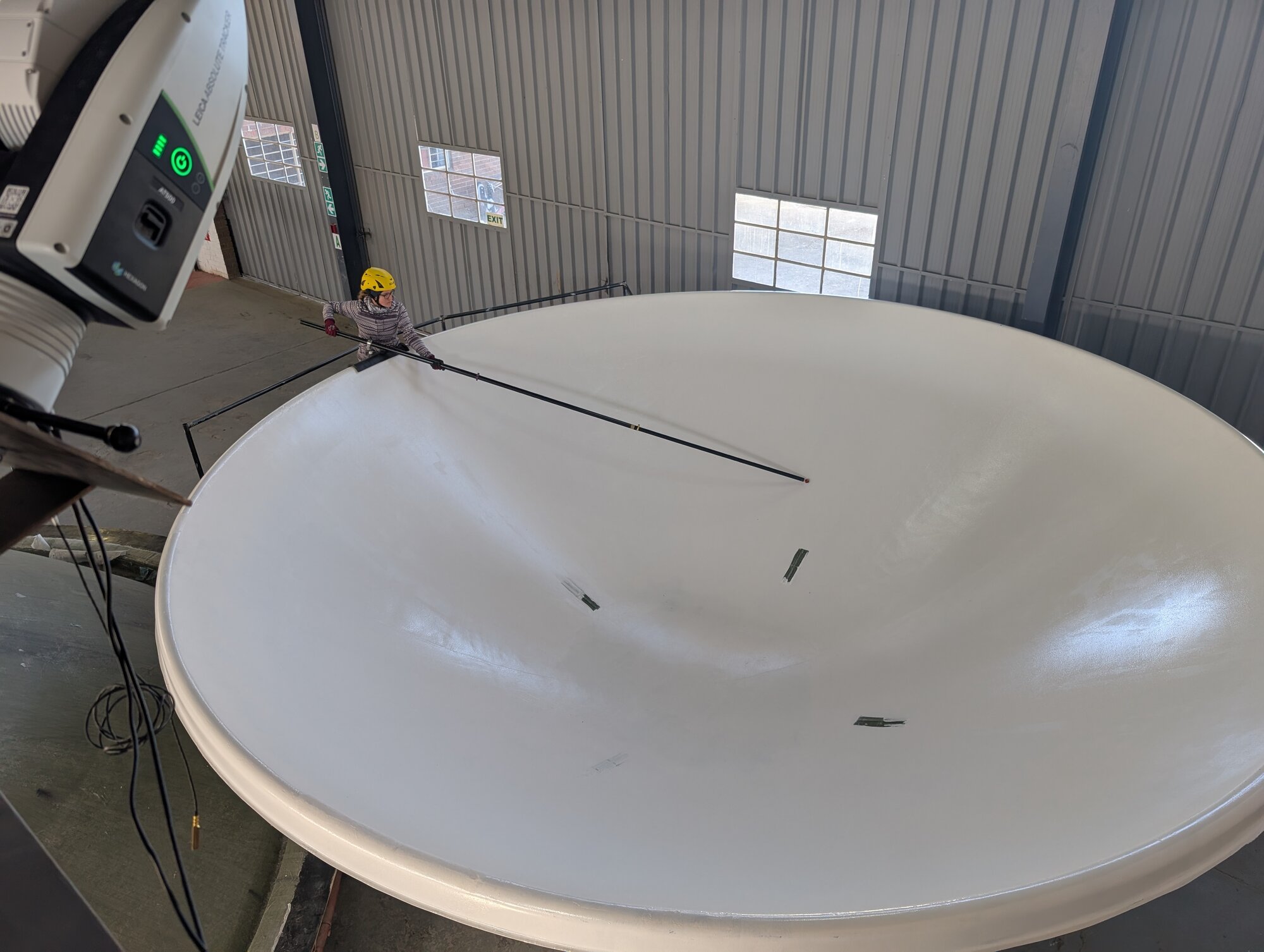}
        \caption{}
        \label{fig:lt_img}
    \end{subfigure}
    \caption{(a) Photogrammetry and (b) laser tracker measurement of a dish.}
    \label{fig:lasertracker_dpa}
\end{figure}

For the photogrammetry measurement, we use a DPA Professional system together with the AICON 3D Studio software\footnote{\url{https://hexagon.com/company/divisions/manufacturing-intelligence/aicon}}. The DPA Professional system consists of a calibrated camera, two scale bars for size reference, and a reference cross, which defines the initial coordinate system. There are two types of targets: coded and uncoded. All targets consist of white dots surrounded by a black ring. Coded targets are used by the software for image registration, while uncoded targets serve purely as measurement points. We place the targets onto the dish as shown in Figure~\ref{fig:dpa_img} and take approximately \num{200} photographs per dish measurement. Thanks to their high-contrast design, the targets stand out clearly against the background, and the camera flash provides additional illumination. Measurements are therefore possible under a wide range of lighting conditions, including outdoors on site, even in direct sunlight. 

AICON 3D Studio processes the images and produces a 3D point cloud of the target positions. For each target, it provides the uncertainty of its position. For our dish measurements, this is typically \qty{0.02}{\milli\meter} per coordinate in the factory and \qty{0.07}{\milli\meter} on site, where the measurement conditions are less controlled. Both are small compared to the typical surface deviations we aim to measure. In addition, the manufacturer's calibration of the system confirms that distances of up to \qty{2.9}{\meter} are measured with an error below \qty{0.06}{\milli\meter}.

We use the following analysis for both the photogrammetry and the laser tracker data. The modifications required for the laser tracker are described in Section~\ref{sec:lasertracker}. Both instruments provide the 3D points $\vec{x}_i$ measured on the surface of the object. The dishes, as well as the molds and the plug, can be described by a paraboloid 
\begin{equation}\label{eq:paraboloid}
    z(x,y;\vec{p}) = \frac{(x-x_0)^2+(y-y_0)^2}{4f} + z_0 ,
\end{equation}
with $\vec{p}=(f, x_0, y_0, z_0)$, where $f$ is the focal length and $(x_0, y_0, z_0)$ is the position of the vertex. The focal length is a free parameter of the fit, so all focal lengths quoted in this paper are best-fit values. Expanding Equation~\ref{eq:paraboloid} yields a polynomial in $x$ and $y$ whose coefficients enter linearly, so we can fit it using a linear least-squares method. Our reference frame is a Cartesian coordinate system with the vertex of the paraboloid at the origin and its axis of symmetry along the $z$-axis. The raw data, however, are recorded in the arbitrary coordinate system of the measurement device. Therefore, we need to find the rotation angles $\alpha$ and $\beta$ about the $x$- and $y$-axes for which the axis of symmetry of the paraboloid is parallel to the $z$-axis, while the vertex position is a free parameter of the fit. Because the paraboloid is rotationally symmetric, no rotation about the $z$-axis is needed. Following \citet{Aditya2024}, we determine these rotation angles by minimizing the root-mean-square error of the residuals. For given angles, each measured point $\vec{x}_i$ is rotated into $\tilde{\vec{x}}_i = (\tilde{x}_i, \tilde{y}_i, \tilde{z}_i)^\mathrm{T} = R_y(\beta)\,R_x(\alpha)\,\vec{x}_i$, where $R_x$ and $R_y$ are rotation matrices about the $x$- and $y$-axes. The paraboloid (Equation~\ref{eq:paraboloid}) is then fitted to the rotated points, and the residual of the $i$th point is defined as its axial ($z$) distance to the best-fit model,
\begin{equation}\label{eq:res}
    \mathrm{res}_i = \tilde{z}_i - z(\tilde{x}_i, \tilde{y}_i; \hat{\vec{p}}),
\end{equation}
where $\hat{\vec{p}}$ are the best-fit parameters. The root-mean-square error is then
\begin{equation}\label{eq:rms}
    \mathrm{RMS}= \sqrt{\frac{1}{n}\sum_{i=1}^n \mathrm{res}_i^2},
\end{equation}
where $n$ is the total number of data points.

The RMS depends on the number and distribution of the measured points, which differ between instruments and measurement runs. To make measurements with different point distributions comparable, we define a polar root-mean-square error ($\mathrm{pRMS}$). The datasets do not cover the full dish radius ($r = \qty{3}{\meter}$) because measurements close to the rim cannot be taken consistently. To ensure complete coverage, we therefore restrict the analysis to $r_{\mathrm{max}} = \qty{2.7}{\meter}$. Because our dishes are under-illuminated, the feed illuminates the inner region more strongly than the rim, so this restriction captures the part of the surface that is most relevant for the beam. Within this region, we linearly interpolate the residuals onto a polar grid of 50 rings with a radial spacing of $\Delta r = \qty{54}{\milli\meter}$. The number of points on each ring is proportional to its radius, so that the spacing along each ring is also approximately $\Delta r$ and the grid has a uniform point density (7987 points in total). Finally, we calculate the RMS (Equation~\ref{eq:rms}) of the interpolated residuals to obtain the $\mathrm{pRMS}$.

\subsection{Laser Tracker}\label{sec:lasertracker}
For the laser tracker measurements, we use a Leica Absolute Tracker AT500\footnote{\url{https://hexagon.com/products/leica-absolute-tracker-at500}}, which tracks the position of a retro-reflector using a laser. When measuring the dishes, molds, or plug, we use it in the continuous distance mode, taking a data point every \qty{10}{\milli\meter} of retro-reflector movement. Figure~\ref{fig:lt_img} shows a measurement of a dish with the laser tracker. According to the manufacturer, the accuracy of a measured point is \qty{15}{\micro\meter} plus \qty{6}{\micro\meter} per meter of distance to the tracker. At our measurement distances of up to \qty{7.5}{\meter}, this is below \qty{0.06}{\milli\meter}, which is small compared to the surface deviations we aim to measure.

We analyze the 3D point cloud using the same fitting framework as described in Section~\ref{sec:photogrammetry}. Since the laser tracks the center of the retro-reflector rather than the surface directly, the radius of the retro-reflector (\qty{19.05}{\milli\meter}) must be accounted for. The paraboloid in Equation~\ref{eq:paraboloid} is therefore replaced by its parallel curve (Equation~\ref{eq:parallel_z}), which is non-linear in its parameters, so we use a non-linear least-squares method. The residuals are computed as in Equation~\ref{eq:res}, with the parallel curve as the model. A more detailed treatment of this offset is provided in Appendix~\ref{app:parallelcurve}.

\subsection{Reflectometer}
While the laser tracker and photogrammetry allow us to measure the outer surfaces and geometry of the device under test, the electromagnetic performance of the dishes depends on the shape of the embedded aluminum mesh. Because the mesh is embedded within the fiberglass, its surface cannot be measured directly using optical methods. On selected dishes, we use the reflectometer as a spot check after measuring the fiberglass surface to verify that the aluminum mesh is embedded at a uniform depth within the fiberglass. In this section, we describe the design (Section~\ref{sec:ref_sims}) and calibration (Section~\ref{sec:refcal}) of the reflectometer. The measurements on a dish are presented in Section~\ref{sec:refres}.

\subsubsection{Design and Simulations} \label{sec:ref_sims}
\begin{figure}[t]
    \centering
    \begin{subfigure}[b]{1.0\textwidth}
        \centering
        \includegraphics[width=\linewidth]{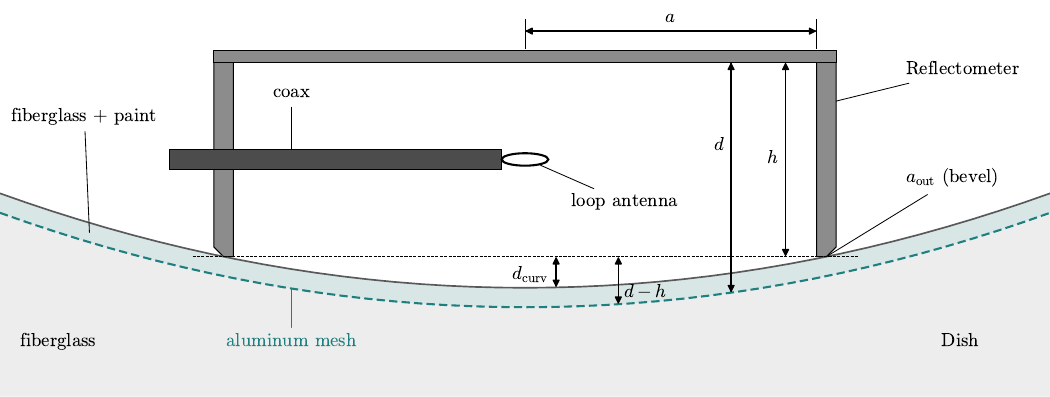}
        \caption{}
        \label{fig:ref_schematic}
    \end{subfigure}
    \begin{subfigure}[b]{0.48\textwidth}
        \centering
        \includegraphics[width=\linewidth]{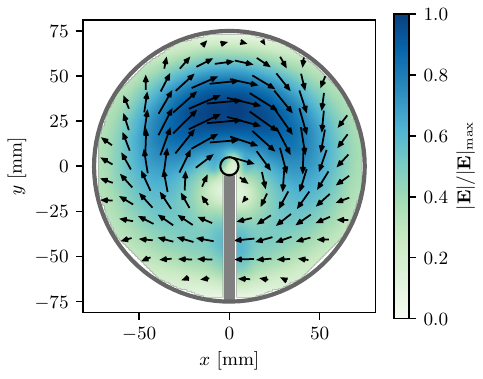}
        \caption{}
        \label{fig:ref_field_horizontal}
    \end{subfigure}
    \hfill
    \begin{subfigure}[b]{0.48\textwidth}
        \centering
        \includegraphics[width=\linewidth]{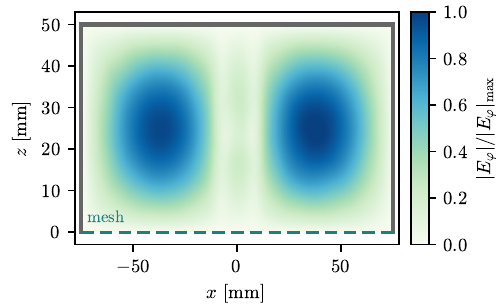}
        \caption{}
        \label{fig:ref_field_vertical}
    \end{subfigure}
    \caption{(a) Schematic cross-section of the reflectometer resting on the dish (not to scale). (b) Simulated electric field of the $\mathrm{TE}_{011}$ mode in the horizontal cut at mid-height, at the height of the loop antenna. (c) Simulated azimuthal field $E_\varphi$ in a vertical cut through the cavity axis, which vanishes at the mesh.}
    \label{fig:reflectometer}
\end{figure}

Because the resonance frequency of a cavity is governed by its geometry, a cylindrical cavity with a known height-dependent resonance frequency can be used as a distance sensor. The reflectometer is such a cylindrical cavity with one open end, which is pressed against the dish so that the aluminum mesh acts as the cavity lid (see the schematic in Figure~\ref{fig:ref_schematic} and a photograph in Figure~\ref{fig:refcalibration_img}). In this setup, the resonance frequency becomes a function of the cavity height and, consequently, the distance from the reflectometer to the mesh. The electromagnetic field in the cavity forms standing waves, so-called modes. In transverse electric (TE) modes, the electric field has no component along the cavity axis, while in transverse magnetic (TM) modes, the magnetic field has no axial component. The resonance frequency for a specific $\mathrm{TE}_{nml}$ mode in cylindrical coordinates---where $n$, $m$, and $l$ represent the azimuthal, radial, and axial field variations, respectively---is given by
\begin{equation} \label{eq:freqtodepth}
	f_{nml}^{\mathrm{TE}} = \frac{c}{2\pi}\sqrt{\left(\frac{p'_{nm}}{a}\right)^2 + \left(\frac{l\pi}{d}\right)^2},
\end{equation}
where $c$ is the speed of light, $a$ is the cavity radius, $d$ is the cavity height, and $p'_{nm}$ is the $m$th zero of the derivative of the $n$th Bessel function \cite{Pozar2012}. For the $\mathrm{TM}_{nml}$ modes, $p'_{nm}$ is replaced by $p_{nm}$, the $m$th zero of the $n$th Bessel function itself. The reflectometer measures the difference $d-h$ between the cavity height $d$ obtained from the resonance frequency and the height $h$ of the reflectometer, i.e., the distance from the cavity rim to the mesh. We assume the relative permeability and relative permittivity inside the cavity to be approximately one. The thin layers of fiberglass and paint directly on the mesh have a negligible effect on the $\mathrm{TE}_{011}$ mode (this is the mode we use for the measurement as discussed below), because its azimuthal electric field vanishes at the conducting lid (Figure~\ref{fig:ref_field_vertical}).

Because the measured distance represents an average over the area covered by the cavity opening, the cavity must be kept small relative to the dish dimensions. Additionally, the resonant frequencies must be low enough to be effectively reflected by the mesh, i.e., the wavelength ($\approx \qty{7.7}{\centi\meter}$ at \qty{3.9}{\giga\hertz}) must be much larger than the mesh openings of \qtyproduct{1.6 x 3.2}{\milli\meter}. We built our reflectometer based on the design described by \citet{Pieters2022}, targeting resonant modes in the \qtyrange{3}{4}{\giga\hertz} range, which is the working range of our vector network analyzer (VNA). For signal transmission and reception, a loop antenna with a radius of approximately \qty{5}{\milli\meter} and a wire diameter of \qty{1.2}{\milli\meter} is used. The cavity resonator itself has a radius of $a = \qty{75}{\milli\meter}$ and a height of $h = \qty{50}{\milli\meter}$.

For measuring the cavity height, we use the $\mathrm{TE}_{011}$ mode, because its surface currents are purely azimuthal and vanish at the edge of the cylinder (Figure~\ref{fig:ref_field_horizontal}). Therefore, no surface currents need to flow between the side wall and the mesh acting as the cavity lid, so that no physical contact between the two is required. This contact-free operation is ideal for measuring the depth of the aluminum mesh in the dish, where the fiberglass layer separates the reflectometer from the mesh. From Equation~\ref{eq:freqtodepth} we find the resonance frequency of this mode to be $f_{011}^{\mathrm{TE}}= \qty{3.864}{\giga\hertz}$. However, there is another mode at the same frequency, namely the $\mathrm{TM}_{111}$ mode, since $p'_{01}=p_{11}=3.832$. This mode has high surface currents at the edge and must therefore not be used. Electromagnetic simulations with CST Studio Suite\footnote{\url{https://www.3ds.com/products/simulia/cst-studio-suite}} indicate that structures inside the cavity that are not accounted for in the theoretical model, i.e., the coax cable entering through the side wall and the loop antenna at its end, shift the $\mathrm{TM}_{111}$ mode to higher frequencies for the closed resonator, largely separating it from the $\mathrm{TE}_{011}$ resonance mode. The $\mathrm{TE}_{011}$ mode is also slightly shifted to \qty{3.87}{\giga\hertz}. Figures~\ref{fig:ref_field_horizontal} and~\ref{fig:ref_field_vertical} show cuts through the simulated field of this mode: the electric field circulates azimuthally, with its maximum at about half the cavity radius and at mid-height, and is somewhat perturbed by the coax in the lower half of the horizontal cut.

With the VNA, we measure the reflection coefficient $S_{11}$ of the reflectometer, i.e., the fraction of the signal fed into the cavity that is reflected back. Resonance frequencies can be identified in $S_{11}$ through three main approaches: locating deep magnitude dips, finding deramped phase peaks, or detecting phase flips from dips to peaks. To utilize phase information, the underlying linear phase slope is removed by subtracting a linear fit, yielding the \textit{deramped} phase. To isolate the $\mathrm{TE}_{011}$ mode resonance frequency, we select the highest-frequency dip deeper than \qty{5}{\deci\bel} between \qty{3.70}{\giga\hertz} and \qty{3.86}{\giga\hertz} as seen in the calibration and accept phase peaks and phase flips only within $\pm\qty{2}{\mega\hertz}$ of that dip. The median of the three values is used as the resonance frequency. Using Equation \ref{eq:freqtodepth}, the cavity height is calculated from the measured resonance frequency, and from it the depth $d-h$.

The curvature of the dish adds an offset to the measured depth: the cavity rim rests on the concave surface, so the mesh in the center of the opening is farther away than at the rim. For our dishes this is an offset of \qty{0.8}{\milli\meter} at the dish vertex and \qty{0.5}{\milli\meter} at the dish edge, creating a difference of \qty{0.3}{\milli\meter} between the edge and the center. We therefore have to take the dish curvature into account, since the difference of \qty{0.3}{\milli\meter} is comparable to or larger than the mesh--depth variations we aim to detect. The offset $d_{\mathrm{curv}}$ is given by \citet{Pieters2022} as
\begin{equation}\label{eq:d_curv}
    d_{\mathrm{curv}} = \frac{a_{\mathrm{out}}^2}{\sqrt{32f^2+8r^2}},
\end{equation}
where $a_{\mathrm{out}}=\qty{77.5}{\milli\meter}$ is the outer radius of the reflectometer at the bevel (where the rim touches the dish), $f$ is the dish focal length and $r$ the horizontal distance of the reflectometer from the dish axis.

\subsubsection{Calibration}\label{sec:refcal}
\begin{figure}[t]
    \centering
    \begin{subfigure}[b]{0.48\textwidth}
        \centering
        \includegraphics[width=\linewidth]{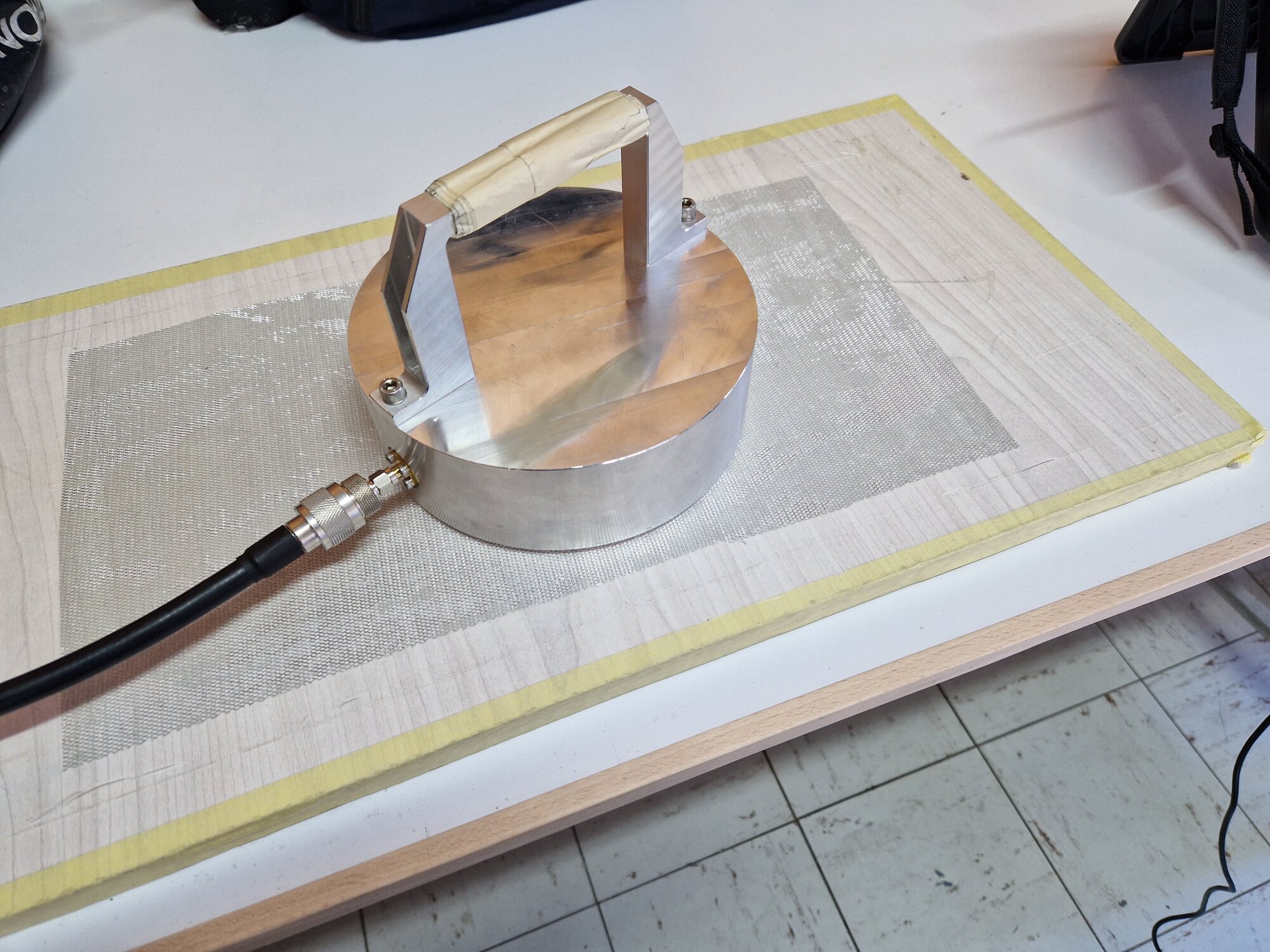}
        \caption{}
        \label{fig:refcalibration_img}
    \end{subfigure}
    \hfill
    \begin{subfigure}[b]{0.48\textwidth}
        \centering
        \includegraphics[width=\linewidth]{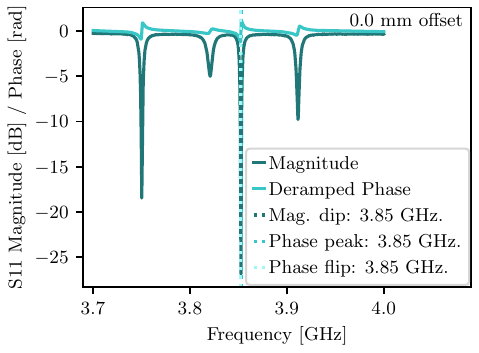}
        \caption{}
        \label{fig:refcalibration_0offset}
    \end{subfigure}
    \hfill
    \begin{subfigure}[b]{1.0\textwidth}
        \centering
        \includegraphics[width=\linewidth]{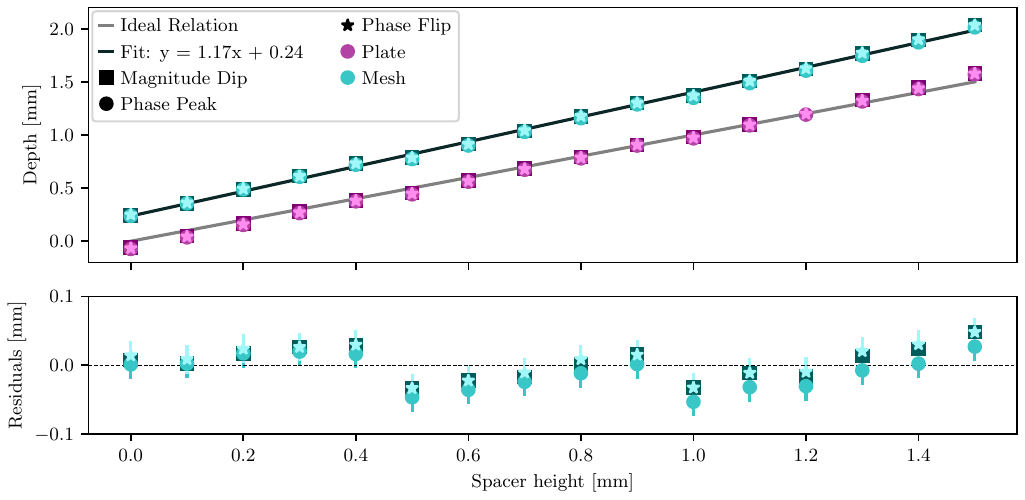}
        \caption{}
        \label{fig:refcalibration_distrelation}
    \end{subfigure}
    \caption{Calibration of the reflectometer. (a) Reflectometer placed on the calibration board and connected to a VNA for $S_{11}$ parameter measurements. (b) Deramped phase and magnitude at zero offset on the resin-bonded aluminum mesh with the three estimates of the $\mathrm{TE}_{011}$ resonance marked. (c) Measured depth versus true spacer height using Teflon sheets. Results for the solid aluminum plate (magenta) and aluminum mesh (turquoise) are shown alongside the ideal relation (gray line) and a linear fit to the mesh data (black line); the marker shapes indicate the three resonance-identification methods, with residuals of the aluminum mesh calibration with respect to the linear fit plotted below.}
    \label{fig:refcalibration}
\end{figure}

The reflectometer is calibrated prior to every measurement session. We perform calibrations either using a flat aluminum plate or a sample of the same aluminum mesh that is used in the dish production. To ensure stability and flatness during calibration, the aluminum mesh was bonded with resin to a flat wooden substrate. The distance between the reflectometer and the plate/mesh is set with Teflon spacer sheets ranging from \qtyrange{0}{1.5}{\milli\meter} in \qty{0.1}{\milli\meter} steps. For each spacer height, we measure $S_{11}$ and calculate the distance as described in Section~\ref{sec:ref_sims}. The experimental setup and calibration results are shown in Figure~\ref{fig:refcalibration}.

As shown in Figure~\ref{fig:refcalibration_distrelation}, the calibration curve using the solid aluminum plate agrees well with the true spacer height. In contrast, the calibration using the aluminum mesh exhibits a \qty{0.24}{\milli\meter} offset and a slightly different slope of \num{1.17} (for the measurement shown). It is possible that part of the offset or all of it comes from the resin that was used to fix the mesh onto the flat wooden board. The remaining part is attributed to the effective reflection plane of the mesh, which lies slightly behind the wires. Because the reflectometer will be used on actual dishes, calibrations must be performed directly on the aluminum mesh, with a linear correction applied to subsequent measurements.  Since the linear correction removes all contributions, a resin layer on the board leads to measured depths that are a lower limit on the true depth.

The residual plot in Figure~\ref{fig:refcalibration_distrelation} confirms that a linear fit models the mesh calibration data accurately, with a residual RMS of about \qty{0.02}{\milli\meter}, and that a compensation of the depth according to this linear fit is needed to obtain the actual depth. The step-like feature occurring every \qty{0.5}{\milli\meter} is a systematic artifact introduced by the Teflon spacer sheets used to set the offsets (specifically, transitioning from four \qty{0.1}{\milli\meter} sheets to a single \qty{0.5}{\milli\meter} sheet). Nevertheless, this systematic error remains within the required accuracy of \qty{0.1}{\milli\meter}.

\section{Plug}\label{plug}
\begin{figure}[t]
    \centering
    \begin{subfigure}[b]{0.48\textwidth}
        \centering
        \includegraphics[width=\linewidth]{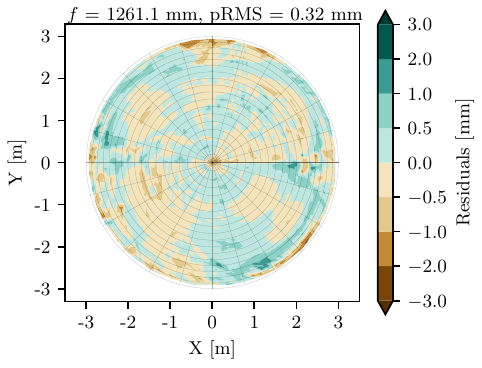}
        \caption{}
        \label{fig:plug_M12}
    \end{subfigure}
    \hfill
    \begin{subfigure}[b]{0.48\textwidth}
        \centering
        \includegraphics[width=\linewidth]{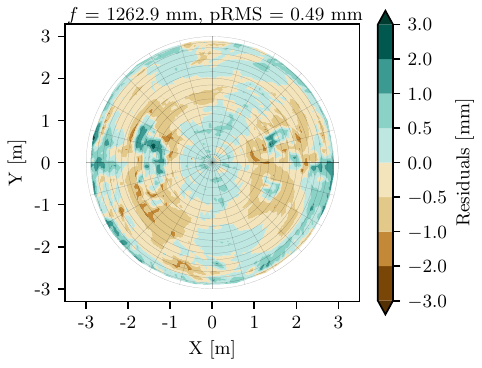}
        \caption{}
        \label{fig:plug_M34}
    \end{subfigure}
    \caption{Best-fit surface residuals of the plug from laser tracker measurements (a) before pulling molds 1 and 2 and (b) before pulling molds 3 and 4.}
    \label{fig:plug}
\end{figure}

The plug was fabricated from two sections that were assembled after delivery to the factory in Carnarvon, South Africa. Transportation and joint assembly introduced surface distortions. Following several iterations of laser tracker measurements and manual rework on the plug's surface, the plug was qualified for the production of the first two molds. Prior to pulling the first mold, the surface residuals of the plug (Figure \ref{fig:plug_M12}) exhibited a polar $\mathrm{RMS} = \qty{0.32}{\milli\meter}$ (pRMS) relative to a best-fit paraboloid with a focal length of \qty{1261.08}{\milli\meter}.

After molds 1 and 2 were produced during the 2024/2025 southern summer, the plug remained unused for  several months. Seasonal temperature variations from summer to winter, combined with ambient factory temperature (which can vary by \qty{50}{\degreeCelsius}), induced further surface distortions. Because the plug is constructed primarily of wood on a steel support structure, it is sensitive to thermal and humidity fluctuations. Consequently, the surface required additional rework. Prior to producing molds 3 and 4 in winter 2025, the resulting surface residuals (Figure \ref{fig:plug_M34}) had a polar $\mathrm{RMS} = \qty{0.49}{\milli\meter}$ relative to a best-fit focal length of \qty{1262.88}{\milli\meter}. Notably, the best-fit focal length shifted by nearly \qty{2}{\milli\meter} between the two production phases.

\section{Molds}\label{molds}
The monolithic molds are fabricated from fiberglass using the plug, and each rests on a steel support structure with twelve floor contact points. Because the factory floor is uneven, each mold must first be leveled by adjusting the leg heights of its support structure. In the absence of a flat reference plane, iterative laser tracker measurements across the entire mold surface provide feedback on the required leg height adjustments. Minor surface rework on some of the molds was also required to achieve a best-fit pRMS below \qty{0.6}{\milli\meter} across all three surveyed molds. This upper threshold of \qty{0.6}{\milli\meter}~$\mathrm{pRMS}$, slightly stricter than the \qty{0.7}{\milli\meter} RMS derived in Section~\ref{sec:introduction}, was set to maintain sufficient margin for the final dishes to meet the \qty{1}{\milli\meter}~$\mathrm{pRMS}$ target specification.

\begin{figure}[t]
    \centering
    \begin{subfigure}[b]{0.48\textwidth}
        \centering
        \includegraphics[width=\linewidth]{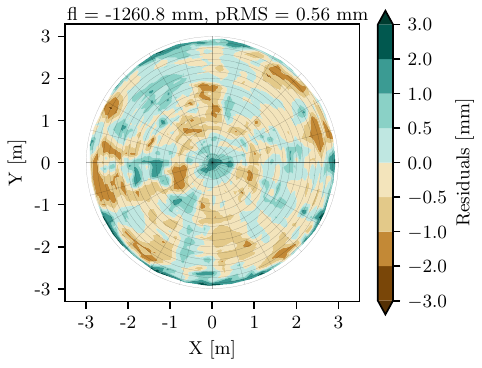}
        \caption{}
        \label{fig:molds_M1}
    \end{subfigure}
    \hfill
    \begin{subfigure}[b]{0.48\textwidth}
        \centering
        \includegraphics[width=\linewidth]{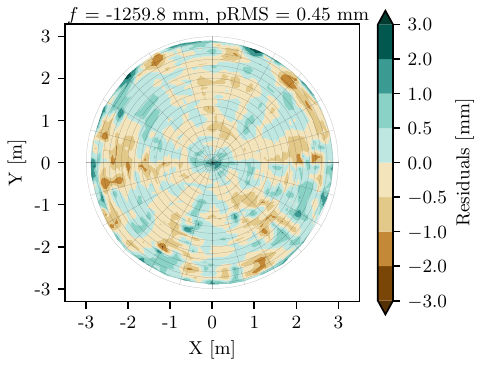}
        \caption{}
        \label{fig:molds_M2}
    \end{subfigure}
    \hfill
    \begin{subfigure}[b]{0.48\textwidth}
        \centering
        \includegraphics[width=\linewidth]{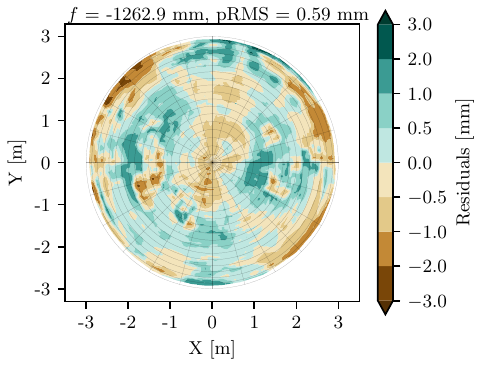}
        \caption{}
        \label{fig:molds_M3}
    \end{subfigure}
    \caption{Best-fit surface residuals of molds 1--3 (a)--(c) from laser tracker measurements, plotted in the same coordinate system as the plug measurements.}
    \label{fig:molds}
\end{figure}

Figure \ref{fig:molds} shows the best-fit residuals of molds 1--3 obtained from laser tracker measurements. Consistent with the plug measurements, the focal lengths of molds 1 and 2 differ from mold 3 by \qtyrange{2}{3}{\milli\meter}. Comparing these with the plug residuals reveals similar, inverted spatial features, particularly for molds 2 and 3, which underwent minimal to no surface rework. Mold 4 remains positioned on the plug to protect the plug surface and has not yet been surveyed. The focal lengths and pRMS values of the plug, the molds, and the dishes produced from them are summarized in Table~\ref{tab:summary}.

\section{Dishes}\label{dishes}\label{sec:dishmet}
In this section, we first verify with the reflectometer that measuring the fiberglass surface is sufficient to characterize the reflective mesh (Section~\ref{sec:refres}). On this basis, we then present the surface metrology of the dishes in the factory and on site, including the mount-induced quadrupole distortions and their mitigation (Section~\ref{sec:dishsurface}).

\subsection{Reflectometer Results}\label{sec:refres}
\begin{figure}[t]
    \centering
    \begin{subfigure}[b]{1.0\textwidth}
        \centering
        \includegraphics[width=\linewidth]{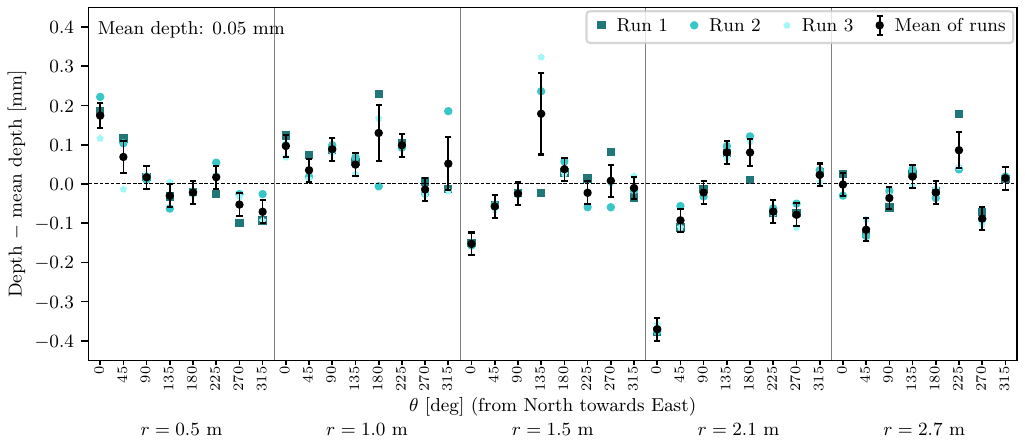}
        \caption{}
        \label{fig:ref_depths}
    \end{subfigure}
    \hfill
    \begin{subfigure}[b]{0.48\textwidth}
        \centering
        \includegraphics[width=\linewidth]{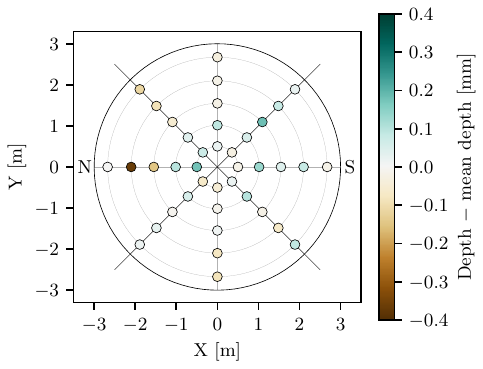}
        \caption{}
        \label{fig:ref_map}
    \end{subfigure}
    \caption{(a) Reflectometer measurement of Dish~0038 providing the mesh depth relative to its mean. The measurement points are labeled by radius $r$ and azimuth $\theta$ (running from North toward East); the three runs are marked by different colors and the black points show their mean with the standard error of the mean as error bars (see Section~\ref{sec:refres}). The mean depth is a lower limit for the embedded depth of the aluminum mesh. (b) The mean of the three runs is also shown on the dish, in the same format as the surface residual plots from the laser tracker and photogrammetry measurements; the feed legs are indicated by the diagonal lines.}
    \label{fig:reflectometer_dish}
\end{figure}

To verify that the aluminum mesh is embedded at a uniform depth below the surface of the fiberglass dishes, we measured Dish~0038 with the reflectometer. The measurements were taken at 40 positions: five rings at radii between \qty{0.5}{\meter} and \qty{2.7}{\meter}, each with eight points at \ang{45} spacing. The vertex was not measured due to the central hole. The full measurement was repeated three times to assess repeatability. Each run started with a check point on the calibration board, which reproduced the calibration zero to within \qty{0.02}{\milli\meter}. Figure \ref{fig:reflectometer_dish} shows the relative depth obtained from these measurements, which were taken after the dish had been painted. On Dish~0001 we measured the same positions before and after painting and found that the paint adds about \qty{0.15}{\milli\meter} on average and, because its thickness varies, also contributes to the deviation. Since this is a difference between two measurements, it does not depend on a possible layer of resin on the calibration board.

As discussed in Section \ref{sec:refcal} the reflectometer only provides a lower limit on the absolute depth, which is \qty{0.05}{\milli\meter} on this dish, since the calibration board may have a thin layer of resin on top of the mesh which contributes to the depth measured during the calibration. Therefore, Figure \ref{fig:reflectometer_dish} shows the depth relative to its mean. We find that the measurement runs are very repeatable, since the median of the per-point standard deviation of the three runs is \qty{0.02}{\milli\meter}. The error bars in Figure~\ref{fig:ref_depths} show the standard error of the mean. They combine the scatter of the three runs, with the pooled repeatability of \qty{0.05}{\milli\meter} as a lower bound, and the spread of the three resonance-frequency estimates, each divided by the square root of the number of runs. The positions of measurements on a dish could only be marked to within a few centimeters. The resulting error in the curvature correction is estimated to be below \qty{0.02}{\milli\meter}. The point-to-point variation of \qty{0.10}{\milli\meter} RMS is therefore significant. The largest deviation from the mean is \qty{-0.37}{\milli\meter} at $r=\qty{2.1}{\meter}$ toward the North. The point at $r=\qty{1.5}{\meter}$ in the Southeast has a comparably large standard error. It sits close to one of the feed legs, where the resin can be thicker and the result depends on the exact placement. Neither of the two points stands out in the surface residuals measured with photogrammetry and over all measurement points the depth also does not correlate with the surface measurements.

Compared with the pRMS of the surface residual measured using photogrammetry, which was \qtyrange{0.8}{0.9}{\milli\meter} for the same dish, the variation of the mesh depth is negligible: adding it in quadrature changes the pRMS by less than \qty{1}{\percent}. Based on this spot check, we conclude that measuring the fiberglass surface with either photogrammetry or laser tracking provides a good approximation of the shape of the reflective mesh when evaluating the effect on the primary beams.

\subsection{Dish Surface Metrology}\label{sec:dishsurface}
\begin{figure}[t]
    \centering
    \begin{subfigure}[b]{0.48\textwidth}
        \centering
        \includegraphics[width=\linewidth]{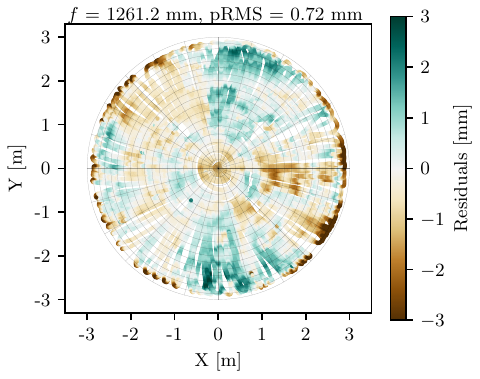}
        \caption{}
        \label{fig:dish7_lt}
    \end{subfigure}
    \hfill
    \begin{subfigure}[b]{0.48\textwidth}
        \centering
        \includegraphics[width=\linewidth]{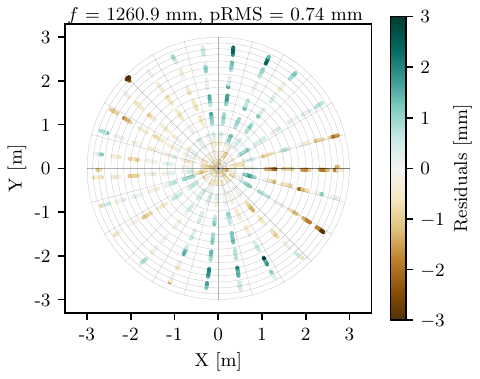}
        \caption{}
        \label{fig:dish7_ph}
    \end{subfigure}
    \begin{subfigure}[b]{0.48\textwidth}
        \centering
        \includegraphics[width=\linewidth]{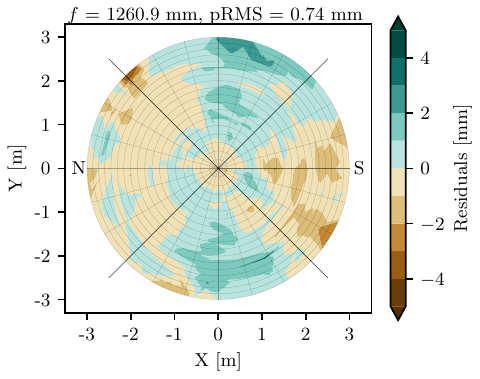}
        \caption{}
        \label{fig:dish7_fac}
    \end{subfigure}
    \begin{subfigure}[b]{0.48\textwidth}
        \centering
        \includegraphics[width=\linewidth]{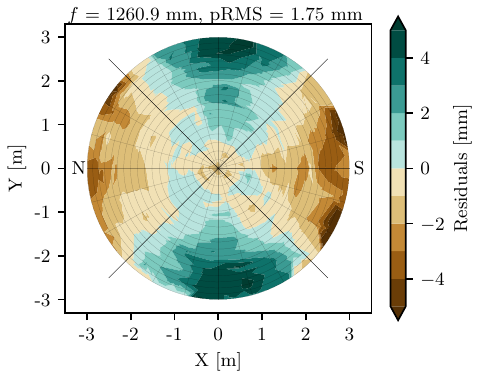}
        \caption{}
        \label{fig:dish7_site}
    \end{subfigure}
    \caption{Dish metrology on Dish~0007 with (a) the laser tracker and (b) the photogrammetry system. (c) Photogrammetry measurement in the factory without the mount and (d) first measurement on site on the mount, before the intervention. Panels (c) and (d) are linearly interpolated, with nearest-neighbor values at the rim, and shown as contour plots.}
    \label{fig:dish7}
\end{figure}

In Section \ref{sec:refres} we find that measuring the fiberglass surface is sufficient for making statements about the electromagnetically reflective surface of the embedded mesh. To test whether the sparser photogrammetry measurement reproduces the results of the dense laser tracker measurement, we surveyed Dish~0007 with both systems. Figure \ref{fig:dish7} shows that although the laser tracker measurement is much denser, both measurements agree on the RMS value to the required accuracy. As expected, the large-scale features agree very well too. Given the practical advantages discussed in Section~\ref{sec:equipment}, we primarily use the photogrammetry system for dish measurements. The laser tracker is only used occasionally on the dishes to make sure there are no small-scale deviations arising from, for example, degradation of the molds. We also use the photogrammetry measurements to verify that the feed is positioned within the tolerances \cite{Studer2026}. Since the feed position is defined relative to the best-fit paraboloid of the dish, the dish surface has to be measured together with the feed. Photogrammetry captures both in a single measurement, whereas the laser tracker would require a full surface scan each time.

The dishes in the factory are measured while the backing ring is standing on a leveled platform. We found that if the ground is not level, this has a non-negligible effect on the surface of the dishes. The dishes are only put onto the mounts shortly before transport, since with the mount attached, it is no longer practical to take measurements inside the factory. For the first 37 dishes transported to the Swartfontein site we performed measurements in the factory and found a mean best-fit pRMS of $\qty{0.7\pm0.1}{\milli\meter}$, with the best-fit pRMS of all dishes below \qty{1.0}{\milli\meter}. Due to the different focal length of mold 3, the spread in focal length is larger, $f= \qty{1261.7\pm1.5}{\milli\meter}$, whereas the dishes from each individual mold scatter by only \qtyrange{0.2}{0.5}{\milli\meter} (Table~\ref{tab:summary}). We can conclude that the dishes produced in the factory fulfill the requirement of pRMS $\leq \qty{1}{\milli\meter}$. A more detailed treatment of the dishes from different molds can be found in \citet{Studer2026}.
\begin{table}[h]
\centering
\begin{threeparttable}
\caption{Best-fit focal length $f$ and pRMS of the plug, the molds, and the dishes measured in the factory.}
\label{tab:summary}
\begin{tabular}{l c c c c}
\hline
Component & Instrument & $N$ & $f$ [mm] & pRMS [mm] \\
\hline
Plug (before molds 1 and 2) & LT  & 1  & 1261.1 & 0.32 \\
Plug (before molds 3 and 4) & LT  & 1  & 1262.9 & 0.49 \\
Mold 1                      & LT  & 1  & $-1260.8$ & 0.56 \\
Mold 2                      & LT  & 1  & $-1259.8$ & 0.45 \\
Mold 3                      & LT  & 1  & $-1262.9$ & 0.59 \\
\hline
Dishes from mold 1\tnote{a} & DPA & 8  & $1261.1 \pm 0.5$ & $0.63 \pm 0.12$ \\
Dishes from mold 2\tnote{a} & DPA & 18 & $1260.6 \pm 0.5$ & $0.67 \pm 0.15$ \\
Dishes from mold 3\tnote{a} & DPA & 11 & $1263.8 \pm 0.2$ & $0.77 \pm 0.09$ \\
\hline
\end{tabular}
\begin{tablenotes}
\footnotesize
\item Negative focal lengths indicate the convex surface of the molds. LT: laser tracker, DPA: photogrammetry.
\item[a] Mean and standard deviation over the first 37 dishes installed at the Swartfontein site, measured in the factory with the feed legs assembled (see \citealt{Studer2026} for details). The measurement uncertainty, estimated from 25 repeated measurements of a single dish, is \qty{0.2}{\milli\meter} in $f$ and \qty{0.04}{\milli\meter} in pRMS.
\end{tablenotes}
\end{threeparttable}
\end{table}

The dishes are also measured on site using photogrammetry to make sure that they are not damaged by transport and to investigate if the mount makes a non-negligible difference. We find a mean best-fit focal length of $f=\qty{1261.3\pm1.4}{\milli\meter}$ with a corresponding pRMS of \qty{1.1\pm0.6}{\milli\meter} in our first measurement run of the first 37 dishes. In this run, we observed a quadrupole-like distortion along the North--South axis in many dishes: in 17 of the 37 dishes, the difference in the quadrupole between the high and low side of the fitted quadrupole at the dish rim increased by more than \qty{2}{\milli\meter} on site compared with the factory measurement. One of the dishes with the worst distortions was Dish~0007, shown in Figure \ref{fig:dish7_site}.

\begin{figure}[t]
    \centering
    \includegraphics[width=0.5\textwidth]{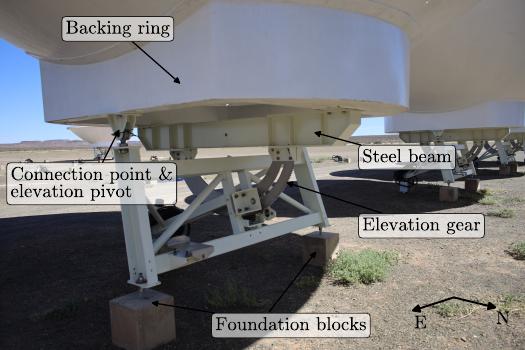}
    \caption{Mount of a HIRAX dish. The backing ring is connected to the mount at four points; the North and South connections are linked by the steel beam of the elevation axis. North points toward the viewer.}
    \label{fig:mount}
\end{figure}

We attribute this distortion to the mount shown in Figure~\ref{fig:mount}. The backing ring of each dish is connected to the mount at four points, which transfers the load to three concrete foundation columns. While the East and West connections are stable, the North and South connections are made via the steel beam of the elevation axis, whose position relative to the backing ring is less well constrained. Small offsets of this beam, as well as uneven bolt torques at these connections, can deform the backing ring and, with it, the dish, resulting in a quadrupole distortion aligned with the North--South axis (Figure~\ref{fig:dish7_site}).

We implemented two mitigations to prevent quadrupole distortions. The first is a defined bolting procedure when mounting the dish onto the mount. This procedure strongly reduces the probability of quadrupole distortions. As a second mitigation, all backing rings except those of the first fourteen dishes at the Swartfontein site have been additionally stiffened: a \qtyrange{10}{12}{\milli\meter} thick layer of high-density foam is bonded to the inner side walls of the backing ring and covered with an additional fiberglass layer. This sandwich construction increases the wall thickness and thus the bending stiffness of the backing ring.

We have also found a method to reduce or remove quadrupole distortions from dishes that have developed a quadrupole during transport and installation on the mount. Since the dishes were cured in their nominal shape, the fiberglass tends to return to this shape once the external stress is removed. To support this, we tension a ratchet strap across the dish between the North and South rims for a few days, applying an inward pull along the North--South axis that counteracts the mount-induced quadrupole distortion. During this time, we also loosen and re-tighten the bolts that connect the dish to the mount, allowing the backing ring to settle on the mount without stress. Due to limited time on site, we applied this procedure only to the dishes with strong quadrupole distortions in the $4\times4$ array (eight dishes in total, including Dish~0007). The remaining nine affected dishes have not been treated yet. For the treated dishes, the average pRMS improved from \qty{1.7\pm0.8}{\milli\meter} to \qty{0.9\pm0.2}{\milli\meter}. The best-fit focal length changed only slightly, from $f=\qty{1261.9\pm1.4}{\milli\meter}$ to $f=\qty{1262.0\pm1.7}{\milli\meter}$; it is therefore on average not significantly affected by the quadrupole distortion. 

Dish~0003 is the only dish we have re-measured several months after the intervention so far. Before the intervention, on February 28, 2026, its pRMS was \qty{1.9}{\milli\meter}. After the ratchet strap was removed on March 6, 2026, the pRMS had decreased to \qty{1.1}{\milli\meter}. The dish was re-measured on August 20, 2026, about five months later, and the pRMS was found to be \qty{0.7}{\milli\meter}, which is very close to the factory measurement of \qty{0.6}{\milli\meter} pRMS. Based on Dish~0003, we expect that the dish surface will continue to relax into its factory shape. However, this needs to be verified by future measurements.

Using the most recent on-site measurement of each of the first 37 dishes (as of September 2026), including the eight dishes after the intervention, we find a mean best-fit focal length of $f=\qty{1261.3\pm1.6}{\milli\meter}$ and a mean pRMS of $\qty{1.0\pm0.3}{\milli\meter}$. Of these 37 dishes, 11 have a best-fit pRMS above \qty{1.0}{\milli\meter}, including the nine affected dishes that have not been treated yet. These results show that it is therefore critical to perform metrology both in the factory and on site, since it allows us to detect issues in the TMA and mitigate them early. We plan to continue monitoring the dishes on site with regular photogrammetry measurements to verify the long-term stability of their surfaces and the effect of the mitigations. The procedure will also be applied to the remaining affected dishes.

\section{Consequences for Systematics in 21 cm Cosmology}\label{forwarding}
Beyond detecting issues in the TMA and manufacturing process, one of the main reasons to perform metrology is to use the resulting surface residuals to evaluate and mitigate their induced systematics for the \qty{21}{\centi\meter} signal detection. First, we want to understand the effect of the surface residuals on the primary beam. For random surface errors, the Ruze formula relates the RMS surface error $\varepsilon$ to the loss in antenna gain, $G/G_0 = \exp[-(4\pi\varepsilon/\lambda)^2]$ \cite{Ruze1966}. For $\varepsilon = \qty{1}{\milli\meter}$ and the shortest HIRAX wavelength of \qty{37.5}{\centi\meter}, the gain loss is only about \qty{0.1}{\percent}. For HIRAX, however, the surface requirement is not driven by efficiency but by the need to know the primary beam: the power scattered by the surface errors ends up in the sidelobes, where it can couple the bright foregrounds into the cosmological observation window if it is not modeled. Moreover, the Ruze formula assumes small-scale random errors, whereas the dominant deviations of our dishes, such as the mount-induced quadrupole, are smooth and large-scale and therefore reshape the beam rather than scatter power. We therefore propagate the measured surfaces directly into electromagnetic simulations of the primary beam with CST Studio Suite, which we also used for the reflectometer simulations (Section~\ref{sec:ref_sims}).

CST requires the dish surface as a continuous CAD model, whereas the metrology provides residuals only at discrete points. We therefore interpolate the residuals and export the resulting surface as a CAD file. Since the outermost photogrammetry targets lie between \qty{2.75}{\meter} and \qty{2.95}{\meter}, we add 100 artificial boundary points evenly spaced on the rim at $r=\qty{3}{\meter}$ using a nearest neighbor model to assign the corresponding residual. Without these, the interpolated surface would not extend to the full dish diameter needed for the CST model. The residuals including the boundary points are linearly interpolated on a regular  $300\times300$ grid spanning $\pm\qty{3.05}{\meter}$. The absolute z-value is regenerated by adding the value of the best-fit paraboloid of this dish to the residuals. Then, a B-spline surface is fitted to this grid and exported as a STEP file which is imported into CST such that the feed sits at the nominal focal length of \qty{1260}{\milli\meter}. The B-spline reproduces the interpolated residuals at the target positions to \qty{0.06}{\milli\meter}\,RMS. To evaluate how well the exported surface represents the real surface, we compare the exported surface that was generated from the photogrammetry measurements of Dish~0007 in the factory with a dense laser-tracker measurement of this same dish taken one day earlier (see Figures~\ref{fig:dish7_ph} and \ref{fig:dish7_lt}, respectively). The exported surface agrees to \qty{0.29}{\milli\meter}\,RMS on scales above $\sim$\qty{200}{\milli\meter} (Gaussian smoothing width). This remaining difference is, however, limited by the agreement between the two measurements rather than by the interpolation. In contrast, smaller scales between the radial target lines are only partially captured. In the following, we use the described procedure to simulate the effect of the surface residuals of the dishes shown in Figures \ref{fig:dish7_fac} and \ref{fig:dish7_site} (these plots are already interpolated up to the edge) on the primary beam and the resulting visibilities. The on-site measurement in Figure~\ref{fig:dish7_site} represents an extreme case: it was taken before the mount-induced quadrupole was mitigated, and its pRMS of \qty{1.75}{\milli\meter} exceeds that of every dish in the latest on-site measurements (mean \qty{1.0\pm0.3}{\milli\meter}). It therefore serves as a worst-case example rather than a typical dish.

\begin{figure}[t]
    \centering
    \begin{subfigure}[b]{1.0\textwidth}
        \centering
        \includegraphics[width=\linewidth]{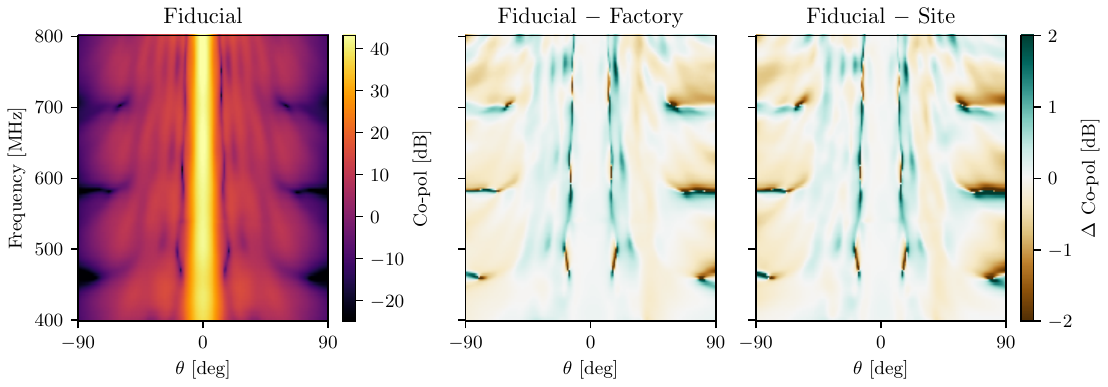}
        \caption{}
        \label{fig:beam_45cut}
    \end{subfigure}
    \hfill
    \begin{subfigure}[b]{1.0\textwidth}
        \centering
        \includegraphics[width=\linewidth]{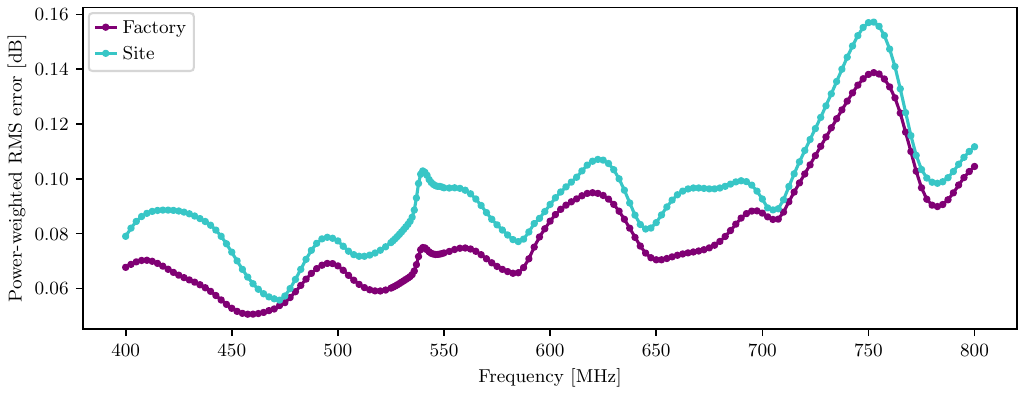}
        \caption{}
        \label{fig:beam_error}
    \end{subfigure}
    \caption{(a) Co-polar far-field E-field (X polarization) along the $\phi=45^\circ$ cut versus zenith angle and frequency. Left: fiducial simulated HIRAX primary beam with a perfect paraboloid. Middle and right: difference (fiducial $-$ model) for the surface residuals of Dish~0007 as measured in the factory and on site using photogrammetry. (b) The power-weighted RMS error of the beam differences for all simulated frequencies.}
    \label{fig:beam}
\end{figure}

The CST model consists of the dish surface and the feed without the feed legs, since we assume that the fiberglass has negligible electromagnetic effects, and we want to isolate the specific effects of dish perturbation here. The feed antenna is a dual-polarized cloverleaf-style dipole described by \citet{Crews2025}, which is still undergoing final fine tuning development. For the perturbed simulations, we use the B-spline surface as the dish surface. We are also not simulating the cables that run through one of the feed legs nor the holes that have been drilled in the dish for drainage of rainwater. For an earlier HIRAX design, \citet{Saliwanchik2021} found that conducting feed legs and the feed cables significantly increase sidelobes and structures in the polarized response. This result motivated the use of fiberglass supports and routing the cables along the symmetry axis. However, in the design of \citet{Saliwanchik2021} the feed leg was just one column with the cable embedded running straight down along the z-axis, whereas in the final design there are four feed leg supports and the cable runs down in one of the legs. Therefore, we will include the feed legs, cables, and drainage holes in future work with the final dish and feed design. The drainage holes used are only \qty{10}{\milli\meter} in diameter and therefore do not have a significant effect on the primary beam, since \citet{Saliwanchik2021} showed that they only matter at a few centimeters in diameter. Figure \ref{fig:beam_45cut} shows the co-polar (Ludwig-3; \citealt{Ludwig1973}) far-field E-field of the X polarization exemplarily along the $\phi=45^\circ$ cut as a function of zenith angle $\theta$ and frequency, simulated in \qty{2.5}{\mega\hertz} steps with a finer \qty{1.0}{\mega\hertz} sampling at \qtyrange{525}{550}{\mega\hertz}. The field is normalized to the stimulated power, so the differences also include changes in the feed dish impedance match. The left panel shows the fiducial beam with a perfect parabolic surface, whereas the middle and right panels show the difference (fiducial $-$ factory/site, as labeled). The residuals used were measured on Dish~0007 in the factory and on site, respectively. As discussed above, the site measurement was taken before the mitigation, so that the site surface differs from the factory surface mainly by the mount-induced quadrupole. To quantify the beam differences, we use the power-weighted RMS error of the co-polar difference over the forward hemisphere,
\begin{equation}\label{eq:beam_rms}
    \Delta_\mathrm{RMS}(\nu) = \sqrt{\frac{\int_{\theta \leq 90^\circ} P_\mathrm{fid}(\theta,\phi)\,\left[E_\mathrm{pert}(\theta,\phi) - E_\mathrm{fid}(\theta,\phi)\right]^2 \mathrm{d}\Omega}{\int_{\theta \leq 90^\circ} P_\mathrm{fid}(\theta,\phi)\,\mathrm{d}\Omega}},
\end{equation}
where $E_\mathrm{fid}$ and $E_\mathrm{pert}$ are the co-polar far fields of the fiducial and the perturbed beam in dB at frequency $\nu$, $P_\mathrm{fid} = |E_\mathrm{fid}|^2$ is the power pattern of the fiducial beam in linear units, and $\mathrm{d}\Omega = \sin\theta\,\mathrm{d}\theta\,\mathrm{d}\phi$. Despite the fact that the surface pRMS is more than doubled (from \qty{0.74}{\milli\meter} in the factory to \qty{1.75}{\milli\meter} on site), the power-weighted RMS error shown in Figure \ref{fig:beam_error} increases only by $\sim$\qty{25}{\percent}, suggesting that this large-scale, smooth deformation reshapes the beam only slightly compared to the deformations already present from the manufacturing process.

\begin{figure}[t]
    \centering
    \begin{subfigure}[b]{1.0\textwidth}
        \centering
        \includegraphics[width=\linewidth]{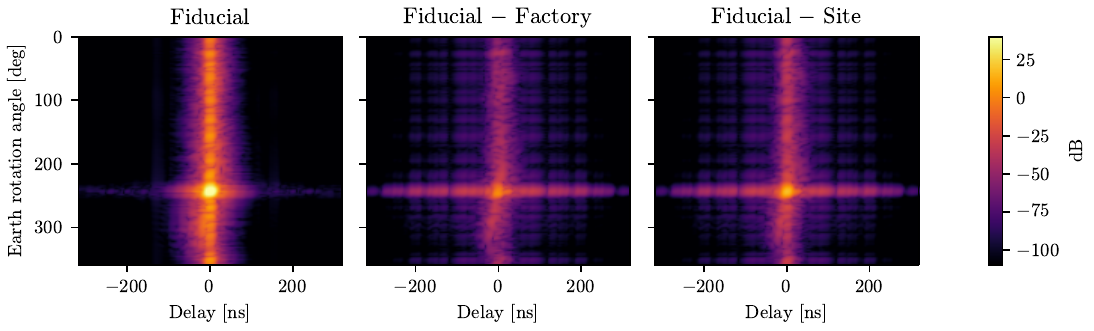}
        \caption{}
        \label{fig:delay_shortbaseline}
    \end{subfigure}
    \begin{subfigure}[b]{1.0\textwidth}
        \centering
        \includegraphics[width=\linewidth]{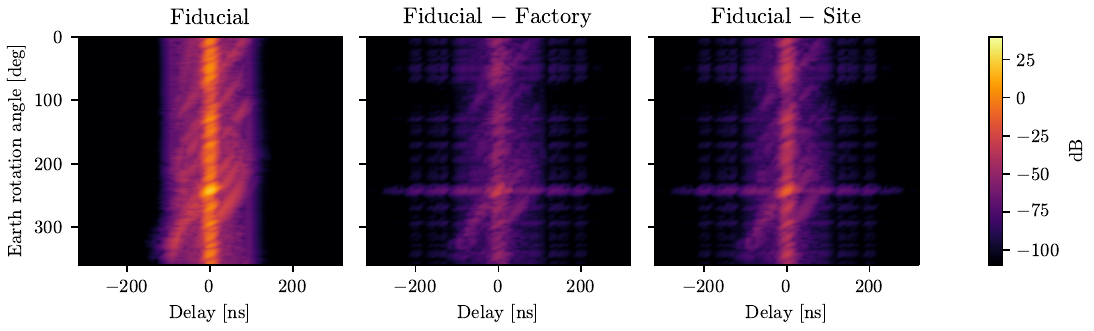}
        \caption{}
        \label{fig:delay_mediumbaseline}
    \end{subfigure}
    \begin{subfigure}[b]{1.0\textwidth}
        \centering
        \includegraphics[width=\linewidth]{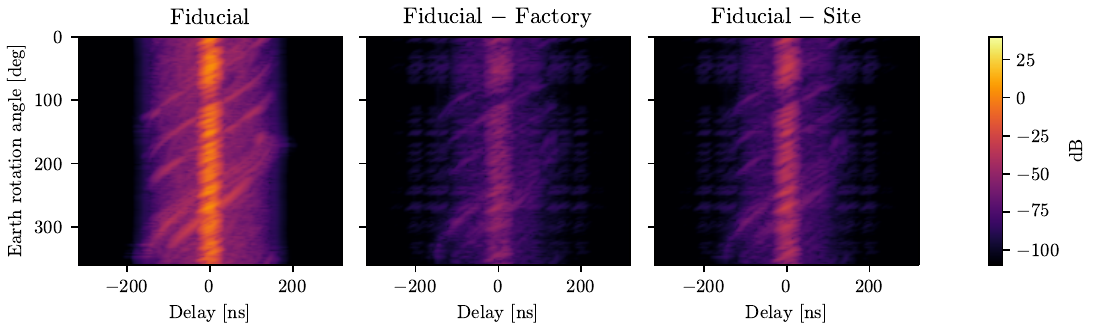}
        \caption{}
        \label{fig:delay_longbaseline}
    \end{subfigure}
    \caption{Delay power spectra for (a) the \qty{6.5}{\meter} east--west baseline, (b) the baseline with \qty{26}{\meter} east--west and \qty{8.5}{\meter} north--south separation and (c) the \qty{45.5}{\meter} east--west baseline between \qtyrange{570.5}{798.4}{\mega\hertz}. Left: fiducial visibilities of the dish -- feed system without any perturbation. Middle and right: visibility difference when one dish has the surface residuals of Dish~0007 as measured in the factory or on site, respectively. Note the large dynamic range of the logarithmic color scale (\qty{150}{dB}): the difference spectra are several orders of magnitude fainter than the fiducial spectrum and would not be visible on a linear scale.}
    \label{fig:delay}
\end{figure}

To demonstrate how the measured surface deviations propagate to the observations, we simulate the resulting visibilities for the different beams. This serves as a first example of the method, which will be extended in future work. For the visibility simulations, we use Spherical Expansions for Radio Visibility Analysis at Large-N (SERVAL) \cite{Serval}. SERVAL calculates the visibilities using cached spherical harmonic expansions and as such is ideal for our use case, since we can calculate the visibilities per beam model without having to rerun the full simulation. For the sky model, we use a diffuse foreground model based on the Global Sky Model \cite{Zheng2017, deOliveira-Costa2008} that has been augmented to include contributions from bright A-team sources, as well as the GLEAM 4Jy catalog \cite{white2026gleam4jyg4jysample, White_2026}. The telescope is pointed to zenith and we use the X polarization of the beam models shown in Figure~\ref{fig:beam} for both antennas. Figure~\ref{fig:delay} shows the delay power spectra of the fiducial visibilities between \qty{570.5}{\mega\hertz} and \qty{798.4}{\mega\hertz}, together with the delay power spectra of the visibility differences for the factory and site beams, for three baselines of increasing length, plotted on a logarithmic scale spanning \qty{150}{dB} to show both the fiducial power and the much fainter differences: a \qty{6.5}{\meter} east--west baseline (Figure~\ref{fig:delay_shortbaseline}), a baseline with \qty{26}{\meter} east--west and \qty{8.5}{\meter} north--south separation (Figure~\ref{fig:delay_mediumbaseline}), and a \qty{45.5}{\meter} east--west baseline (Figure~\ref{fig:delay_longbaseline}). For the visibility differences, one dish of the baseline uses the fiducial beam model, whereas the other uses the perturbed one. The delay transform uses a squared Blackman--Harris window along frequency and is computed for each Earth rotation angle. We restrict the delay space analysis to \qtyrange{570}{800}{\mega\hertz}, since we observe a very sharp squint in the beam around \qty{540}{\mega\hertz} with the current feed model, which spreads power to high delays and would dominate the comparison. This feature is currently being further explored in both simulations and feed design.

For a baseline $\vec{b}$, emission from the sky can produce delays of at most the horizon limit $\tau_\mathrm{h} = |\vec{b}|/c$ \cite{Kim_2022}, which is \qty{21.7}{\nano\second}, \qty{91.2}{\nano\second}, and \qty{151.8}{\nano\second} for the three baselines shown. Spectrally smooth foregrounds are therefore expected close to or within this limit, while spectral structure introduced by the instrument, such as chromatic beam perturbations from surface errors, scatters foreground power to higher delays, where the cosmological signal is to be measured. On all three baselines, the delay range covered by the fiducial visibilities increases with baseline length, and the visibility differences follow the same structure at a level several orders of magnitude below the fiducial power, i.e., they are mainly concentrated at small delays. As expected from the surface residuals of the dish measurements in the factory and on site, the factory surface has weaker deviations from the fiducial; however, its differences extend to relatively higher delays than those of the site surface. The transit of the Galactic center at an Earth rotation angle of $\sim\ang{245}$ causes the bright horizontal stripe, which is most prominent on the short baseline and fades on the longest baseline, where the diffuse emission is increasingly resolved out.

In future analyses, we will use this method to quantify how the measured surface errors affect the recovered \qty{21}{\centi\meter} power spectrum, and apply it to other instrument systematics.

\section{Conclusion}
We presented the metrology procedure for the HIRAX dishes, from the plug and molds to the installed TMA. For the validation of the surface, a laser tracker and a photogrammetry system are used, complemented by a reflectometer. Both datasets are analyzed with the same pipeline, which differs only in the retro-reflector offset correction applied to the laser tracker data. The polar RMS (pRMS), calculated from residuals interpolated onto a fixed polar grid with uniform point density, makes measurements with different sampling densities comparable. 

The plug from which molds~1 and~2 were made had a pRMS of \qty{0.32}{\milli\meter} and a best-fit focal length of \qty{1261.1}{\milli\meter}. During the half-year break between the production of molds~1--2 and molds~3--4, the wooden plug deformed; after rework, it had a pRMS of \qty{0.49}{\milli\meter} and a best-fit focal length of \qty{1262.9}{\milli\meter}. Consequently, the focal lengths of molds~1 and~2 differ from that of mold~3 by \qtyrange{2}{3}{\milli\meter}, and the molds reproduce the surface structure of the plug. All surveyed molds have a pRMS below \qty{0.6}{\milli\meter}.

A reflectometer is used to verify that dish surface metrology results can be used to describe the embedded mesh. This device is calibrated on the actual aluminum mesh, yielding a precise relative depth, while the absolute depth is only a lower limit. The reflectometer measurements confirmed that the variations in the depth of the embedded mesh (\qty{0.1}{\milli\meter} RMS for the measured dish) are negligible compared with the surface residuals. Therefore, measuring only the fiberglass surface using photogrammetry or the laser tracker approximates the reflective surface well. 

We verified that the photogrammetry system produces results comparable to those of the laser tracker, except for features smaller than the target spacing. The focal length and the pRMS that are derived from either measurement device agree within the measurement repeatability. Since photogrammetry is faster and can also be used on site, all dishes are measured with photogrammetry in the factory and on site. 

Due to the aforementioned difference in the focal lengths of the molds, we also see this difference in the dishes produced from them. All dishes measured in the factory fulfill the requirement of a best-fit pRMS below \qty{1.0}{\milli\meter} \citep[see][for the full statistics]{Studer2026}. On site, we observed mount-induced quadrupole distortions in 17 of the first 37 dishes. The two mitigations we implemented (a defined bolting procedure and stiffened backing rings) reduce the chance of a quadrupole developing, but do not fully avoid it. We therefore developed a method to reduce or remove the quadrupole using a ratchet strap that is temporarily inserted into the dishes. For the eight dishes we applied this method to, the average pRMS improved from \qty{1.7}{\milli\meter} to \qty{0.9}{\milli\meter}. However, we need to confirm with more long-term measurements that these fixes are permanent and to see if the surfaces may relax even further. One dish that has been re-measured after about five months relaxed further from a pRMS of \qty{1.1}{\milli\meter} to \qty{0.7}{\milli\meter}.

Finally, we outlined how the metrology measurements can be propagated into primary beams and visibilities. As an example, we used the dish surface residuals of Dish~0007 as measured in the factory and on site, before the quadrupole distortions had been removed, and compared them with a fiducial dish with a perfect paraboloid surface. As expected, the simulation with the larger surface residuals caused larger deviations of the primary beam from the fiducial beam. In delay space, the site surface likewise causes larger differences, whereas the weaker differences of the factory surface extend to relatively higher delays. For both surfaces, the differences are mainly at smaller delays, with the strongest contribution from the transit of the Galactic center, in particular on short baselines.

This paper demonstrated that metrology both in the factory and on site is essential for HIRAX and similar experiments. It helps to identify issues early in production and installation, such as the mount-induced quadrupole. Moreover, the measured surfaces will be propagated into simulations to estimate the effect of these instrument systematics on the visibilities and, ultimately, on the detection of the cosmological \qty{21}{\centi\meter} signal.

\section*{Acknowledgments}
The authors thank Advanced Fibreform and its staff for the dish production and their continued support. We also thank Hexagon for its excellent support with the photogrammetry system and the laser tracker, both purchased from Hexagon. We thank Thierry Viant and Siyabonga Ngcobo for their support with some of the measurements, Nicola Lo Russo for project management support of the Swiss HIRAX team and Robert Becker for building the reflectometer cavity and the pole used to guide the retro-reflector across the dish.

This work was supported in part by the SNSF Flare Grant 216653, the SNSF Lead Agency grant 10.001.432, and the SNSF project grant 200021\_192243. KM and DdV acknowledge support from the National Research Foundation of South Africa. HCC acknowledges the support of the Natural Sciences and Engineering Research Council of Canada (RGPIN-2019-04506, ALLRP 586202-23).

HIRAX is hosted by the South African Radio Astronomy Observatory (SARAO), a facility of the National Research Foundation (NRF). We are grateful to the SARAO technical and site personnel for their support in deployment, commissioning, and on-site operations.

This work made use of the astropy~\cite{astropy:2022, astropy:2018, astropy:2013}{}, healpy~\cite{Zonca2019}{} from HEALPix~\cite{Healpix2005}, numpy~\cite{harris2020array}, scipy~\cite{2020SciPy-NMeth}, and matplotlib~\cite{Hunter:2007} software packages.

\begin{figure}[t]
    \centering
    \resizebox{0.5\columnwidth}{!}{
        \includegraphics{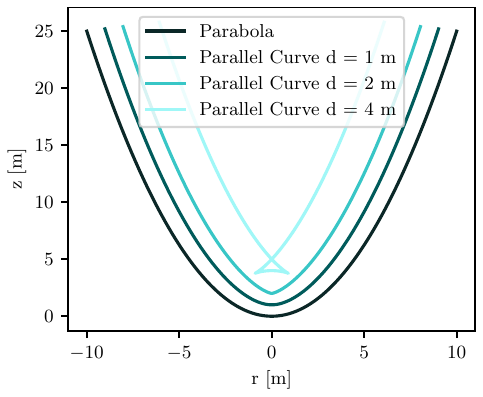}
    }
    \caption{Parallel curves for several offset distances $d$ of a parabola with a focal length of \qty{1}{\meter}.}
    \label{fig:parallelcurve}
\end{figure}

\appendix{Parallel Curve of a Parabola}\label{app:parallelcurve}
When measuring an object with a laser tracker, the sensor traces the parallel curve (the surface offset by the retro-reflector) rather than the physical surface directly. For a paraboloid, this parallel curve is no longer a simple parabola, but a parametric curve. Figure \ref{fig:parallelcurve} shows the parallel curve of a parabola for various offset distances $d$. In extreme cases (e.g., $d = \qty{4}{\meter}$), where the offset distance is large relative to the local radius of curvature, the parallel curve self-intersects near the vertex. In our application, $d$ corresponds to the radius of the retro-reflector ($d = \qty{19.05}{\milli\meter}$ for a standard 1.5-inch retro-reflector), which is small relative to the dish curvature, but must still be explicitly accounted for.

\begin{figure}[t]
    \centering
    \begin{subfigure}[b]{0.48\textwidth}
        \centering
        \includegraphics[width=\linewidth]{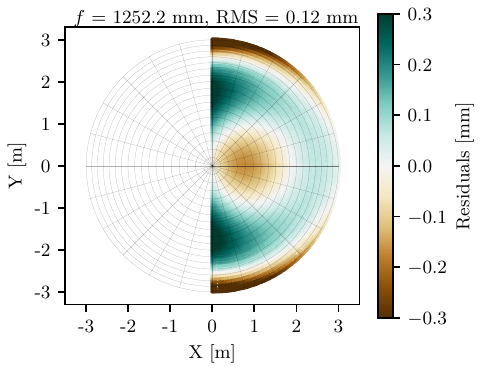}
        \caption{}
        \label{fig:parallelcurve_nocorr}
    \end{subfigure}
    \hfill
    \begin{subfigure}[b]{0.48\textwidth}
        \centering
        \includegraphics[width=\linewidth]{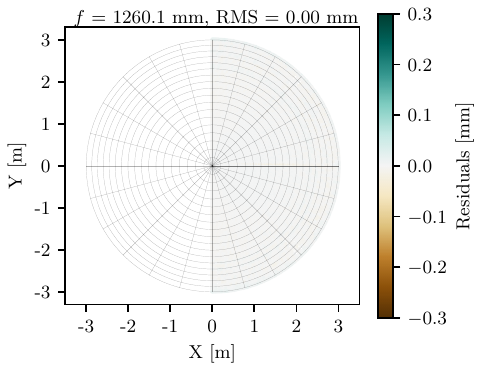}
        \caption{}
        \label{fig:parallelcurve_approxN3}
    \end{subfigure}
    \caption{Fitting a standard parabola (a) without retro-reflector offset correction versus (b) using the fixed-point iteration method with $N=3$ iterations on a simulated laser tracker dataset of a fiducial dish, covering only half of the dish ($x > 0$).}
    \label{fig:parallelcurve_correction}
\end{figure}

Figure \ref{fig:parallelcurve_nocorr} shows the fitting residuals for a simulated fiducial dish measured with a laser tracker when the retro-reflector offset is neglected. The simulated dataset covers only half of the dish ($x > 0$). Since the retro-reflector offset depends only on the radial distance $r$, this is sufficient to demonstrate its effect. For a \qty{6}{\meter} dish with a focal length of \qty{1.26}{\meter}, assuming a simple parabolic surface introduces an error of \qty{7.8}{\milli\meter} in the fitted focal length and induces an artificial residual RMS error of \qty{0.12}{\milli\meter}.

For a parabola defined by $z(r) = \frac{r^2}{4f}$, where $r = \sqrt{x^2 + y^2}$ is the radial distance and $f$ is the focal length, the parametric representation of the parallel curve $(r', z')$ is given by:
\begin{align}
    r'(r) &= r - B(r), \label{eq:parallel_r} \\
    z'(r) &= z(r) + A(r), \label{eq:parallel_z}
\end{align}
where the geometric offset terms $A(r)$ and $B(r)$ are defined as:
\begin{equation}
    A(r) = \frac{d}{\sqrt{1 + \left(\frac{r}{2f}\right)^2}}, \quad \text{and} \quad B(r) = \frac{d \left(\frac{r}{2f}\right)}{\sqrt{1 + \left(\frac{r}{2f}\right)^2}}.
\end{equation}

The measured dataset lies on the $(r', z')$ parallel curve. To perform model fitting, we evaluate $z'(r')$ for a given set of parabolic parameters $\vec{p}$. Because $r'$ is a non-linear function of $r$, we solve Equation \ref{eq:parallel_r} for $r$ using fixed-point iteration:
\begin{equation}
    r^{(k+1)} = r' + B\left(r^{(k)}\right).
\end{equation}
Although machine precision is reached after six iterations, three iterations suffice for our target precision, as demonstrated in Figure \ref{fig:parallelcurve_approxN3}.

\bibliographystyle{ws-jai}
\bibliography{metrology}

\end{document}